\PassOptionsToPackage{hyphens}{url}
\documentclass[letterpaper,twocolumn,10pt]{article}
\usepackage{usenix2019_v3}
\usepackage{tabularx}

\usepackage{tikz}
\usetikzlibrary{positioning,fit,arrows.meta}
\usepackage{color}
\usepackage[dvipsnames]{xcolor}
\hypersetup{
    linkcolor=blue,
    citecolor=red,
    urlcolor=black
}

\usepackage{algorithm}
\usepackage{appendix}
\usepackage{tikz}
\usepackage{amsmath}
\usepackage{amsthm}
\usepackage{listings}
\usepackage{bm}
\usepackage{xspace}
\usepackage{comment}
\usepackage{graphicx}
\usepackage{subcaption}
\usepackage{svg}
\usepackage{booktabs}
\usepackage[normalem]{ulem}
\usepackage{sidecap}
\usepackage{xcolor}
\usepackage[font=small,labelfont=bf]{caption}
\usepackage{tcolorbox}
\usepackage{subcaption}

\usepackage[T1]{fontenc}

\usepackage[noend]{algpseudocode}
\usepackage{amssymb}
\usepackage{multirow}

\usepackage{titlesec}
\usepackage{titling}
\titlespacing{\section}{0pt}{5pt plus 2pt minus 1pt}{2pt plus 1pt minus 2pt}
\titlespacing{\subsection}{0pt}{5pt plus 2pt minus 1pt}{2pt plus 2pt minus 2pt}
\titlespacing{\subsubsection}{0pt}{4pt plus 2pt minus 2pt}{1pt plus 2pt minus 2pt}

\newcommand{\partitle}[1]{\medskip \noindent \textbf{#1}}

\usepackage{enumitem}
\setlist{topsep=0pt, nosep, leftmargin=*}

\DeclareGraphicsExtensions{.png,.pdf}

\usepackage{etoolbox}
\apptocmd{\thebibliography}{\raggedright}{}{}

\newcommand{\sysname}{\textit{FreeInference}\xspace}

\newcounter{finding}

\newcommand{\findingimpbox}[2]{%
\refstepcounter{finding}%
\begin{tcolorbox}[
  colback=black!3!white,
  colframe=black!45!white,
  boxrule=0.5pt,
  arc=1.5pt,
  boxsep=1.5pt,
  left=3pt,
  right=3pt,
  top=2pt,
  bottom=2pt,
  before skip=4pt,
  after skip=2pt
]
\textbf{Finding \thefinding:} #1
\par\vspace{2pt}
#2
\end{tcolorbox}
}

\DeclareSymbolFont{cmletters}{OML}{cmm}{m}{it}
\DeclareMathSymbol{\tau}{\mathord}{cmletters}{28}
\DeclareMathSymbol{\rho}{\mathord}{cmletters}{26}
\DeclareMathSymbol{\kappa}{\mathord}{cmletters}{20}

\begin{document}
\pagestyle{empty}

\date{}

\title{\Large \bf From Requests to Sessions: \\ A Large-Scale Characterization of Human-Driven Agentic Workloads}

\author{
{\rm William Nixon}\\
University of Chicago \& Harvard University
\and
{\rm Muxin Tian}\\
University of Toronto
\and
{\rm Yunjia Zheng}\\
Harvard University
\and
{\rm Haryadi S. Gunawi}\\
University of Chicago
\and
{\rm Juncheng Yang}\\
Harvard University
}

\maketitle
\begin{abstract}
Coding agents are becoming a rapidly growing source of LLM inference traffic, yet their workload characteristics remain poorly understood.
Existing workload studies primarily focus on general LLM traffic, thus providing limited insight into the behavior of agentic workloads.
In this work, we aim to bridge this gap by studying 3.7 months of production traffic from \sysname, spanning 209B input tokens and 12K sessions across 
13 agent harnesses, revealing workload properties hidden through traditional request-centric studies of LLM serving.

Our analysis shows that most agentic sessions are long-lived, consisting of bursts of LLM-tool loops separated by long user idle periods.
Contexts grow substantially but are mostly cached, while outputs remain short, causing cache reads to dominate token volume and API cost.
Active session latency is dominated by tool execution, yet tool parallelism remains uncommon.
Prefix reuse is disrupted by long user idle periods and context mutations performed by the harnesses.
We find that a 15-minute KV-cache retention time captures most practical reuse, while longer retention times provide diminishing returns at substantially higher storage cost.
The trace and analysis pipeline used in this work are available at \url{https://github.com/HarvardMadSys/freeinference_agentic_trace}.

\vspace{-0.5em}

\end{abstract}

\vspace{0.25em}

\section{Introduction}
\label{sec:intro}

Coding agents are becoming an important workload for large language model (LLM) serving systems.
Advances in reasoning and tool use have enabled agents such as Codex~\cite{openai_codex_cli_2026}, Claude Code~\cite{anthropic_claude_code_2026}, Kilo~\cite{kilo_code_2026}, and OpenCode~\cite{opencode_2026} to handle increasingly complex software-engineering tasks by interacting with external environments. Developers are adopting these agents at an increasing rate as
they become more capable and dependable in day-to-day software development.
As their usage grows, serving these workloads efficiently is becoming increasingly
important.

Efficient serving depends on understanding the structure of the workload being served. Prior workload studies have characterized production LLM traffic to guide caching, scheduling, routing, and resource management~\cite{wang_burstgpt_2025,xiang_servegen_2025,wang_kvcache_2025,nixon_year_2026}. These studies largely focus on general or chat-oriented workloads, providing limited visibility into the session-level structure of agentic workloads. Consequently, we still have a limited understanding of how agentic workloads behave in production and how their characteristics should inform the design of efficient serving systems.

Recent work has begun to characterize agentic workloads using benchmarks such
as SWE-Bench, Terminal-Bench, and GAIA~\cite{jimenez_swebench_2024,merrill_terminalbench_2026,mialon_gaia_2023}. These benchmarks provide useful insight into agent behavior, but they are designed primarily to run predefined tasks in controlled settings.
It therefore remains unclear whether workload characteristics observed in these benchmarks reflect how coding agents behave in production, or whether serving-system evaluations based on them generalize to real-world workloads.

\begin{table}[tb]
\centering
\small
\setlength{\tabcolsep}{3pt}
\renewcommand{\arraystretch}{1.06}
\caption{Statistics of the \sysname{} trace. We focus on coding-agent sessions and filter out single-request API traffic and benchmark replay, except for one SWE-Bench replay used for comparison.}
\vspace{-1em}
\label{tab:trace}

\resizebox{\linewidth}{!}{%
\begin{tabular}{@{}l r r @{\hspace{0.8em}} l r r@{}}
\toprule
    \multicolumn{6}{c}{\textbf{Trace Summary}} \\
\midrule
    Time span        & \multicolumn{2}{r}{3.7 months} &
    Sessions         & \multicolumn{2}{r}{12{,}002} \\

    Requests         & \multicolumn{2}{r}{1{,}186{,}582} &
    Tool calls & \multicolumn{2}{r}{1{,}213{,}347} \\

    Input tokens     & \multicolumn{2}{r}{209.2\,B} &
    Output tokens    & \multicolumn{2}{r}{552.5\,M} \\

    Cached tokens     & \multicolumn{2}{r}{197.1 B} &
    Agent harnesses  & \multicolumn{2}{r}{13 (+1)} \\

\midrule
\multicolumn{6}{c}{\textbf{Sessions and Input Tokens by Harness}} \\
\cmidrule(lr){1-3}\cmidrule(lr){4-6}
\textbf{Harness} & \textbf{Sess.} & \textbf{Input Tokens} &
\textbf{Harness} & \textbf{Sess.} & \textbf{Input Tokens} \\

Hermes      & 3{,}953 & 43.1B & OpenCode    & 1{,}733 & 44.2B \\
Pi          & 1{,}499 & 61.2B & SWE-Bench   & 1{,}035 &  1.8B \\
Kilo        &    797 &  8.5B & Codex       &    763 &  6.1B \\
Oh-My-Pi    &    719 & 17.4B & Claude Code &    639 &  8.9B \\
Copilot     &    295 &  5.8B & Zcode       &    197 &  9.4B \\
OpenClaw    &    189 &  1.0B & Cline       &     86 &  1.3B \\
Zoo         &     75 &  0.4B & OpenHands   &     22 &  0.1B \\

\bottomrule
\end{tabular}
}
\vspace{-1em}

\end{table}

In this work, we aim to bridge this gap with a characterization of production
coding-agent workloads using a 3.7-month provider-side trace from \sysname{}.
The trace contains 12K sessions, 1.2M requests, 209B input tokens, and
1.2M tool calls across thirteen agent harnesses. This trace provides
a production-scale view of coding-agent sessions, allowing us to study both
their workload characteristics and implications for LLM serving. We highlight several findings:

\begin{itemize}

\item \textbf{Cache reads dominate session cost.}
As a session progresses, the reusable prefix grows to hundreds of thousands of tokens, while each step contributes relatively few new input and output tokens. Among requests with reported cache usage, cached input accounts for 97\% of token volume and 73\% of API cost.

\item \textbf{Tool execution dominates active-session latency.}
In a typical session, tool calls take longer than either prefill or decoding. Halving tool latency yields a 1.38$\times$ speedup, far exceeding the 1.09$\times$ and 1.16$\times$ gains from halving prefill and decode time, respectively.

\item \textbf{Tool parallelism is underused, while synchronous subagents suffer from stragglers.}
Parallel tool execution reduces repeated LLM--tool round trips, yet 84.5\% of requests issue only one tool call. Subagents are used in only 10.4\% of sessions and are mostly synchronous, with stragglers that can take over $5\times$ longer than the fastest sibling.

\item \textbf{Context mutations are widespread and drive substantial recomputation, yet are necessary to control serving cost.}
Although only 4.0\% of requests modify prior context, mutations occur in 56\% of sessions, challenging the common assumption that agent context grows monotonically. Even with infinite cache retention, mutations account for 62\% of newly prefilled tokens, making them a major source of recomputation.
Counterintuitively, eliminating context-reduction mutations does not generally reduce prefill or cost. Instead, it increases context length, cache-read volume, and the penalty of cache misses. Under a 15 minute cache retention time, eliminating context-reducing mutations can increase prefill and API cost by up to 10\%.

\item \textbf{A 15-minute rule for prefix caching: balancing recomputation and storage cost.}
A 15-minute retention time captures much of the available reuse while keeping provider-side storage cost low. Capturing nearly all reuse requires a day of retention, but incurs 25.6$\times$ higher storage overhead. Harness-provided session-level signals can help reclaim dead blocks and make longer retention practical.

\item \textbf{Benchmark replays are different from human-driven workloads.}
SWE-Bench runs a fixed task based on a long, detailed input, while humans send many short prompts to agents.  Benchmark replays produce sessions that are 9.4$\times$ shorter in duration and 5.1$\times$ smaller in context than human-driven sessions, and require only 5 minutes of retention for ideal prefix reuse versus about one day in production.

\end{itemize}

\begin{table}[t]
\scriptsize
\centering
\setlength{\tabcolsep}{2.8pt}
\renewcommand{\arraystretch}{1.08}
\caption{
Comparison with prior interaction datasets and production LLM workload studies.
We open-source the largest production agentic workload trace with block-level and tool information to date.
\vspace{-1em}
}
\label{tab:workload_comparison}
\resizebox{\linewidth}{!}{%
\begin{tabular}{@{}lccccccc@{}}
\toprule
\textbf{Work} &
\textbf{Span} &
\textbf{Tokens} &
\textbf{Sessions} &
\textbf{Type} &
\textbf{Harnesses} &
\textbf{KV} &
\begin{tabular}[c]{@{}c@{}}\textbf{Unsampled}\\\textbf{Release}\end{tabular} \\
\midrule
ServeGen~\cite{xiang_servegen_2025}
    & 4 mo.  & --          & --     & Serving & --    & -- & -- \\
BurstGPT~\cite{wang_burstgpt_2025}
    & 4 mo.  & 2.18B       & --     & Serving & --    & -- & \checkmark \\
Qwen-Bailian~\cite{wang_kvcache_2025}
    & 2 h    & --          & --     & Serving & --    & \checkmark & -- \\
Mooncake~\cite{qin_mooncake_2025}
    & 1 h    & 356M        & --     & Serving & --    & \checkmark & -- \\
Chutes~\cite{nixon_year_2026}
    & 12 mo. & 38.3T       & --     & Serving & --    & -- & \checkmark \\
WildChat~\cite{zhao_wildchat_2024}
    & 13 mo. & 1.87B       & 1.0M   & Chat    & --    & -- & \checkmark \\
LMSYS-Chat~\cite{zheng_lmsys-chat-1m_2024}
    & 4 mo.  & 577M        & 1.0M   & Chat    & --    & -- & -- \\
\midrule
SWE-chat~\cite{baumann_swe-chat_2026}
    & 3 mo.  & --          & 6.0K   & Agent   & Multi & -- & \checkmark \\
TraceLab~\cite{zhu_tracelab_2026}
    & 8 mo.  & 55.1B       & 4.3K   & Agent   & 2     & -- & \checkmark \\
CacheWise~\cite{tiwari_cachewise_2026}
    & --     & 10M         & 94     & Agent   & 1     & -- & \checkmark \\
Copilot~\cite{liu_agentic_2026}
    & 1 wk   & 95T         & 13.5M  & Agent   & 1     & -- & -- \\
\midrule
\textbf{Ours}
    & \textbf{3.7 mo.}
    & \textbf{209.2B}
    & \textbf{12.0K}
    & \textbf{Agent}
    & \textbf{13 (+1)}
    & \checkmark
    & \checkmark \\
\bottomrule
\end{tabular}
}
\vspace{-1em}
\end{table}

These findings show that production coding-agent workloads exhibit distinct characteristics that are not captured by request-level analyses of LLM serving. Our analysis characterizes these behaviors across diverse production coding agents and motivates treating sessions as the unit for designing and evaluating efficient agent-serving systems. To support further research, we release the trace and analysis pipeline at \url{https://github.com/HarvardMadSys/freeinference_agentic_trace}.

\section{Background}
\label{sec:background}

\subsection{Coding Agents}
\label{sec:background:agents}
Coding agents use LLMs to carry out software-engineering tasks through repeated interaction with tools and their environments~\cite{yang_swe-agent_2024,wang_openhands_2025}. A user typically begins by providing a natural-language task, such as implementing a feature. The agent then executes a ReAct-style loop~\cite{yao_react_2023}. In each iteration, it sends the current context to the model, invokes the requested tools, incorporates their results into the context, and issues another model request. This loop is managed by an agent \emph{harness}. The harness constructs each model request, executes tool calls, and feeds their results back into the context for the next request. A single user task can therefore expand into many model requests and tool calls. For work that spans multiple context windows, harnesses also manage compaction and persistent progress records~\cite{anthropic_long_running_harnesses_2025, anthropic_building_agents_2024}. We describe this execution at three levels:
\begin{itemize}
\item \textbf{Session.} The highest-level unit, spanning the user's end-to-end
interaction with the agent. A session contains one or more turns, accumulating context across its lifetime.

\item \textbf{Turn.} One user-initiated interaction within a session. A turn
begins with a user prompt, after which the agent enters an autonomous LLM--tool loop until it produces a final response and returns control to the
user.

\item \textbf{Step.} One model request within a turn. The first step is
triggered by the user prompt. Subsequent steps are triggered by tool results and
continue the LLM--tool loop until the final step returns a response and ends the
turn.
\end{itemize}

\begin{figure}[t]
    \centering
    \begin{tikzpicture}[
        font=\footnotesize,
        >={Latex[length=1.5mm]},
        node distance=0.35cm,
        stepbox/.style={draw, rounded corners=1.5pt, minimum height=0.5cm,
                        minimum width=1.35cm, inner sep=3pt, align=center, fill=white},
        loopbox/.style={stepbox, fill=black!6},
        turnchip/.style={draw, rounded corners=2pt, minimum height=0.55cm,
                         minimum width=1.1cm, inner sep=3pt, fill=white},
        turnbox/.style={draw, rounded corners=2pt, inner sep=5pt},
        sessionbox/.style={draw, thick, rounded corners=3pt, inner sep=8pt},
        boxtitle/.style={fill=white, inner sep=2pt, anchor=west, xshift=4pt},
        zoom/.style={densely dashed, black!50, thin}
    ]

    \node[turnchip, fill=black!6] (T1) {Turn 1};
    \node[turnchip, right=1.35cm of T1] (T2) {Turn 2};
    \node[right=0.5cm of T2] (dots) {$\cdots$};
    \node[turnchip, right=0.5cm of dots] (TN) {Turn $N$};

    \draw[dashed,->] (T1) -- node[above] {User Idle} (T2);
    \draw[dashed,->] (T2) -- (dots);
    \draw[dashed,->] (dots) -- (TN);

    \node[sessionbox, fit={(T1)(TN)},
          label={[boxtitle]north west:Session}] (S) {};

    \node[loopbox, below=0.8cm of S.south] (l) {Tool + LLM Step};
    \node[stepbox, left=of l] (u) {User Step};
    \node[stepbox, right=0.5cm of l] (f) {Response};

    \draw[->] (u) -- (l);
    \draw[->] (l) -- (f);
    \draw[->] (l.10) to[out=25, in=80, looseness=1.6]
        node[pos=0.35, right=1pt] {Loop} (l.60);

    \node[turnbox, fit={(u)(f)([yshift=8pt]l.north)},
          label={[boxtitle]north west:Turn}] (B) {};

    \draw[zoom] (T1.south west) -- (B.north west);
    \draw[zoom] (T1.south east) -- (B.north east);

    \end{tikzpicture}
    \vspace{-0.5em}

    \caption{
    Coding-agent execution hierarchy. A session is a sequence of user turns
    separated by user idle time. Each
    turn begins with a user step, and continues through a repeated LLM--tool loop.
    }
    \vspace{-1.5em}
    \label{fig:agent:hierarchy}
\end{figure}
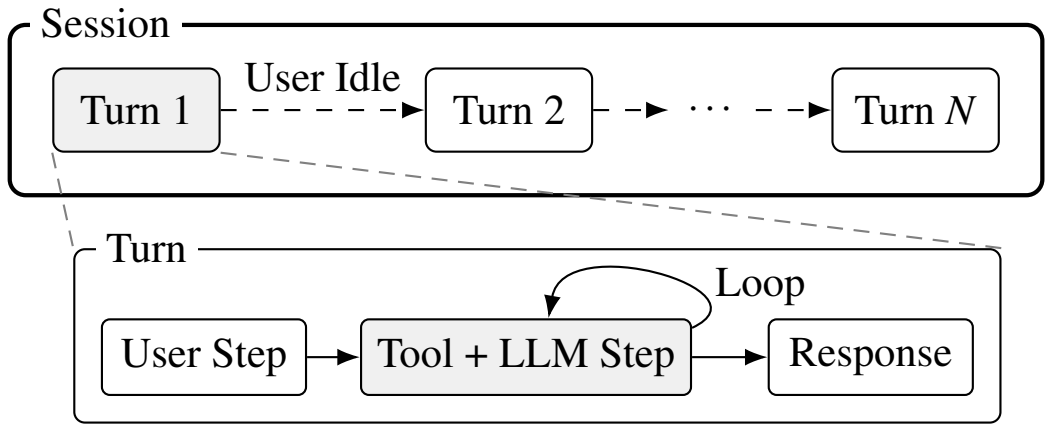

\subsection{LLM Workload Traces}
\label{sec:background:workloads}
Production traces provide realistic traffic for designing and
evaluating LLM serving systems. Prior work has extensively
characterized request-level traffic and
multi-turn conversations~\cite{qin_mooncake_2025,patel2024splitwise,wang_burstgpt_2025,
xiang_servegen_2025,qiu2025modserve,wang_kvcache_2025,
stojkovic_dynamollm_2024,nixon_year_2026}, but fewer studies focus on coding-agent sessions. Evaluations of agent-serving systems often use benchmark-driven workloads such as SWE-Bench, Terminal-Bench, and $\tau$-bench~\cite{jimenez_swebench_2024,merrill_terminalbench_2026,yao2025tau}. Recent characterization studies replay such benchmarks to study requests, tool execution, context
growth, and serving behavior~\cite{yuan_agentic_2026,kim_gaiatrace_2026,
kondrashov_aries_2026,chang_agentsysbench_2026}. However, these evaluations typically run
agents on controlled and isolated tasks, providing a partial view of human-driven agentic workloads.

Recent trace studies have begun to examine agentic workloads. TraceLab~\cite{zhu_tracelab_2026}, CacheWise~\cite{tiwari_cachewise_2026}, and Copilot~\cite{liu_agentic_2026} collect client-side logs from Claude Code, Codex, and Copilot, while SWE-chat~\cite{baumann_swe-chat_2026} collects sessions shared by developers. Table~\ref{tab:workload_comparison} compares these datasets. Existing studies mainly provide client-side traces, making ours the largest provider-side characterization of human-driven agentic workloads with tool-call and block-level metadata to date.

\section{Dataset and Methodology}
\label{sec:dataset}
We analyze 3.7 months of traffic from \sysname{}, a public LLM inference service.\footnote{We analyze only data from users who explicitly consented to research data collection and sharing before using the service.}
\sysname{} serves 12 models through both local compute and remote APIs, processing more than 3 million requests and 500 billion tokens per month. Users worldwide run over 100 different agents on the service.

In this study, we focus on the most popular human-driven production agents. Table~\ref{tab:trace} summarizes the resulting dataset, which contains 12K sessions and 1.2M requests across thirteen agent harnesses. We identify the agent harness from the user-agent field when available and from the system prompt otherwise. All analyses exclude SWE-Bench unless otherwise stated.
Table~\ref{tab:freeinference_trace_fields} summarizes the fields available in the trace. For each request, we record
the input and output text along with their associated tool calls. We also log metadata including the timestamp, model, and anonymized user identifier, together with serving measurements such as input, output, and cached token counts, completion latency, and time to first token (TTFT). For requests forwarded externally, we use the reported latency measurements. As a result, metrics such as TTFT may include internal buffering or queueing delays.

\begin{table}[t]
    \small
    \centering
    \setlength{\tabcolsep}{4pt}
    \renewcommand{\arraystretch}{1.06}
    \caption{Key fields available in the \sysname{} production trace.}
    \label{tab:freeinference_trace_fields}

    \begin{tabularx}{\columnwidth}{@{}lX@{}}
    \toprule
        \textbf{Field} & \textbf{Description} \\
    \midrule
        \texttt{request\_id}
            & Request IDs \\

        \texttt{user\_id}
            & Anonymized user IDs \\

        \texttt{model\_id}
            & Model used \\

        \texttt{harness} & Harness inferred from user-agent or system prompt \\

        \texttt{session\_id}
            & Reconstructed session ID\\

        \texttt{messages}
            & Prompt and response text \\

        \texttt{timestamps}
            & Request timing and latency \\

        \texttt{token\_counts}
            & Input, output, and cached tokens \\

        \texttt{tool\_calls}
            & Tool-call metadata and results \\
    \bottomrule
    \end{tabularx}
    \vspace{-1.5em}
\end{table}

\partitle{Session Reconstruction.}
The inference API is stateless, and explicit session identifiers are not sent by most harnesses. We therefore reconstruct sessions from request
histories. A natural approach is strict prefix matching, where a request is
linked to a prior request only if it preserves the full previous input as a
prefix. However, this approach splits sessions too aggressively whenever harnesses modify earlier context and break prefixes. We instead reconstruct sessions using replayed LLM outputs. Although harnesses may modify earlier context, a later request typically retains the previous LLM
output in its input history. We therefore link requests by matching the
earlier output against the later request's history. For tool-calling responses,
we link requests using the tool-call ID. Otherwise, we match the assistant
message to its replay in a later request.

We validate the reconstructed
sessions on harnesses that provide explicit session identifiers.
In this subset, 95\% of reconstructed sessions match the harness-provided sessions one-to-one.
Most mismatches occur when a harness regenerates its session identifier after inactivity, splitting one logical conversation across multiple sessions. To preserve reuse across long idle periods, we do not impose an inactivity cutoff during reconstruction; such cutoffs can instead be applied during analysis if desired.

\begin{figure*}[!t]
    \centering
    \begin{subfigure}[b]{0.245\textwidth}
        \includegraphics[width=\linewidth]{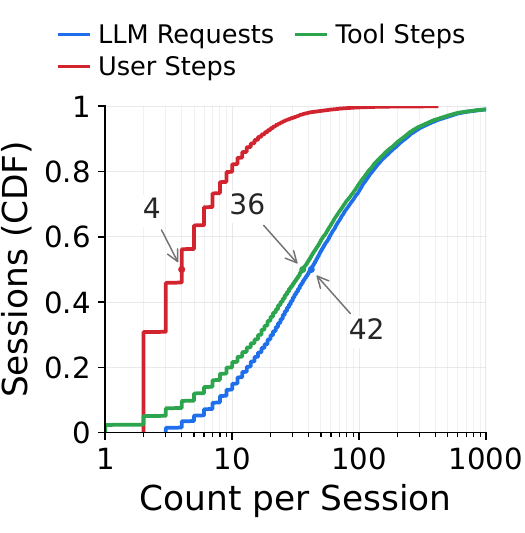}
        \caption{Counts per session}
        \label{fig:sess:turns}
    \end{subfigure}
    \hfill
    \begin{subfigure}[b]{0.245\textwidth}
        \includegraphics[width=\linewidth]{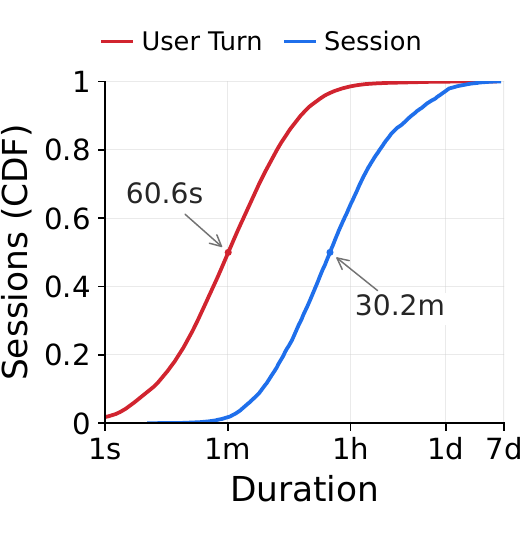}
        \caption{Turn and session duration}
        \label{fig:sess:durations}
    \end{subfigure}
    \hfill
    \begin{subfigure}[b]{0.245\textwidth}
        \includegraphics[width=\linewidth]{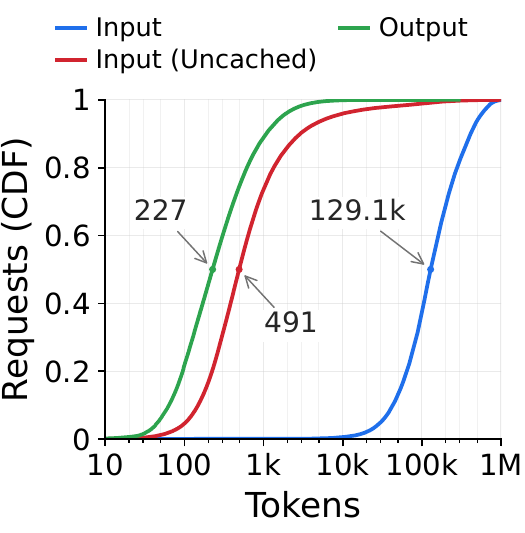}
        \caption{Tokens per request}
        \label{fig:sess:tokenmix}
    \end{subfigure}
    \hfill
    \begin{subfigure}[b]{0.245\textwidth}
        \includegraphics[width=\linewidth]{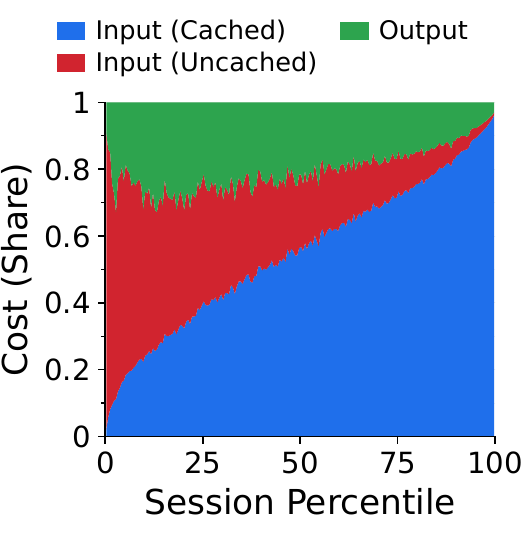}
        \caption{Token cost share by session}
        \label{fig:sess:session_tokenshare}
    \end{subfigure}
    \vspace{-0.8em}
    \caption{(a) Sessions contain a few user
    steps but tens to hundreds of LLM requests, most of them triggered by tools. (b) A single user turn lasts from a few seconds to more than 24 hours, while a typical session lasts from a few minutes to almost one week.
    (c) Requests carry long inputs, with most tokens being cached.
    (d) The cost of most sessions is dominated by prefix-cache hits.}
    \vspace{-1em}
    \label{fig:sess:structure}
\end{figure*}

\begin{figure}[!t]
    \centering
    \begin{subfigure}[b]{0.49\columnwidth}
        \includegraphics[width=\linewidth]{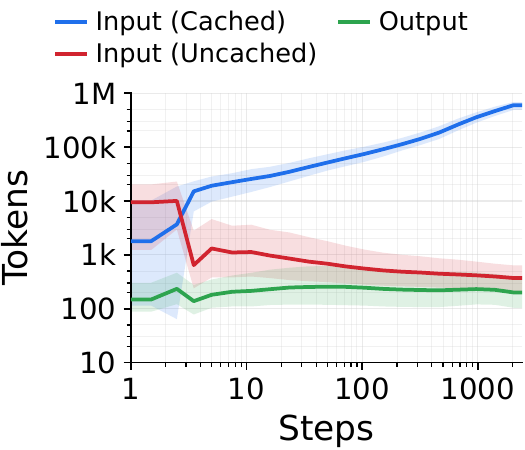}
        \caption{Token growth by step}
        \label{fig:sess:growthsplit}
    \end{subfigure}
    \hfill
    \begin{subfigure}[b]{0.49\columnwidth}
        \includegraphics[width=\linewidth]{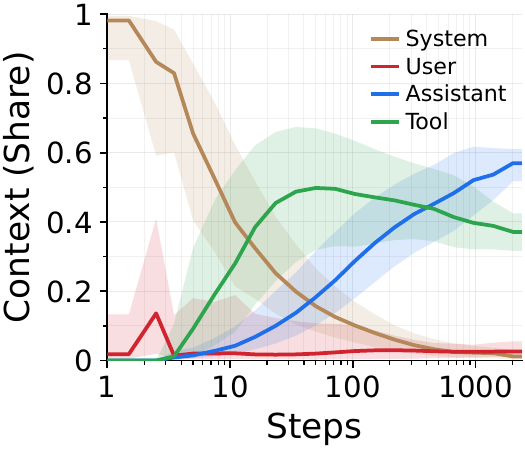}
        \caption{Context share by step}
        \label{fig:sess:ctxbydepth}
    \end{subfigure}
    \vspace{-0.5em}
    \caption{Context composition changes as a session progresses. Shaded areas show the P25--P75 ranges.
    (a) Cached tokens accumulate rapidly across steps, while uncached input and output remain small.
    (b) Earlier turns are dominated by the system prompt, middle turns are dominated by tool results, and later turns are dominated by LLM responses.
    }
    \vspace{-1em}
    \label{fig:sess:growth}
\end{figure}

\section{Sessions}
\label{sec:sessions}

We first study coding-agent sessions in terms of turns and the steps within
them. We then examine how context grows, where time is
spent, and how users prompt agents across turns.

\subsection{Session Structure}
\label{sec:sessions:structure}

\partitle{Sessions are mostly tool and LLM-driven.}
Figure~\ref{fig:sess:turns} shows that sessions contain only a few user steps but tens to hundreds of steps in total, with some sessions reaching thousands.
Sessions have a median of 4 user steps, but 36 tool and 42 LLM steps per session.
LLM and tool steps closely track each other at nearly a one-to-one ratio, showing that most activity within a session is driven by the LLM--tool loop.

\partitle{Sessions last for hours, while each user turn runs for minutes.}
A session consists of multiple user turns, each beginning with a user prompt followed by an LLM--tool loop.
Figure~\ref{fig:sess:durations} compares the duration of individual user turns with the sessions that contain them.
The median user turn lasts about one minute, while the median session lasts 30 minutes, roughly 30$\times$ longer. The longest 10\% of sessions exceed 7.7 hours. This gap is driven primarily by idle time between turns rather than active execution. Once a turn completes, users may spend substantial time thinking, typing, or stepping away before issuing the next request.
Session duration is therefore made up of two distinct components: fast LLM--tool execution loops within turns and longer idle gaps between \textit{multiple user turns}.

\begin{figure*}[!tb]
    \centering

    \begin{subfigure}[b]{0.24\textwidth}
        \includegraphics[width=\linewidth]
        {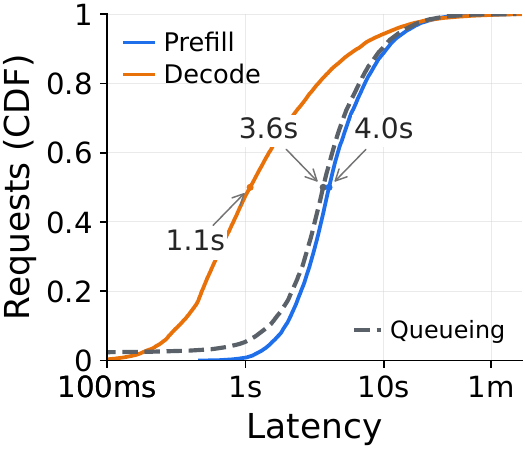}
        \caption{Minimax-M2.7}
        \label{fig:sess:ttft-hitmiss}
    \end{subfigure}
    \hfill
    \begin{subfigure}[b]{0.24\textwidth}
        \includegraphics[width=\linewidth]
        {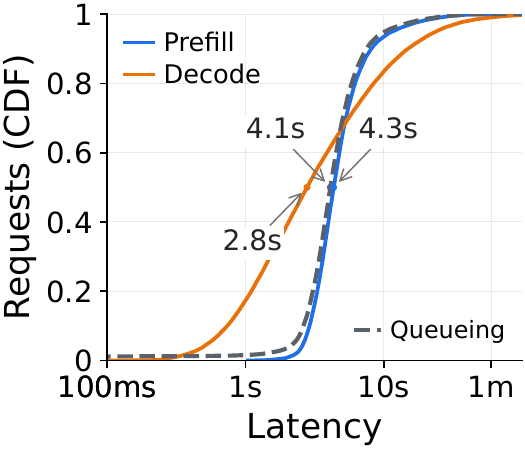}
        \caption{Kimi-K2.7-Code}
        \label{fig:sess:ttft-decode}
    \end{subfigure}
    \hfill
    \begin{subfigure}[b]{0.24\textwidth}
        \includegraphics[width=\linewidth]
        {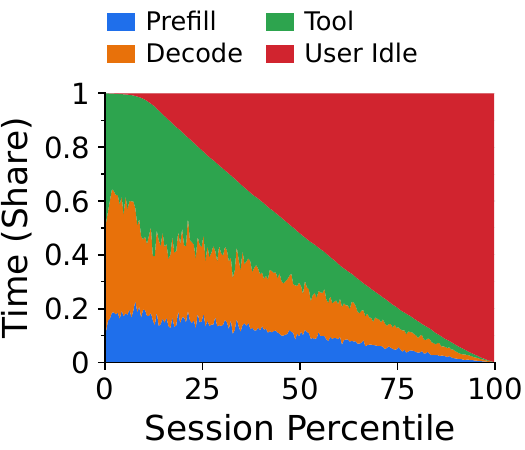}
        \caption{Session time breakdown}
        \label{fig:sess:composition}
    \end{subfigure}
    \hfill
    \begin{subfigure}[b]{0.24\textwidth}
        \includegraphics[width=\linewidth]
        {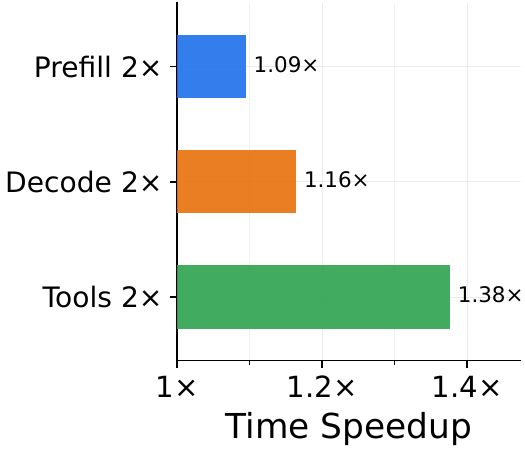}
        \caption{What-if analysis}
        \label{fig:sess:whatif}
    \end{subfigure}
    \vspace{-0.5 em}

    \caption{
    Request and session latency have different bottlenecks. Request latency is strongly shaped by TTFT serving overheads. (a, b) For externally routed models like Minimax-M2.7 and Kimi-K2.7-Code, TTFT is dominated by these overheads rather than pure prefill.
    (c) At the session level, tool execution and user idle time account for much
    of the session time. (d) With user idle time excluded and each tool gap capped at 15 minutes, accelerating tools
    yields larger gains than accelerating prefill or decode.
    }
    \label{fig:sess:latency}
\end{figure*}

\subsection{Tokens and Cost}
\label{sec:sessions:tokens}

\partitle{Fresh prefill and output per request are small; API cost is dominated by prefix-cache hits.}
Figure~\ref{fig:sess:tokenmix} shows that requests carry large contexts but add relatively few new tokens. The median request contains roughly 129K input tokens, yet only about 500 are uncached, roughly 260$\times$ fewer than the total input. Outputs are small at about 200 tokens per request. Thus, agentic workloads are less prefill-heavy than their raw input sizes suggest.
Figure~\ref{fig:sess:session_tokenshare} shows the consequence at the workload level using Claude Fable 5 pricing~\cite{anthropic_pricing_2026}, where cached input is priced at \$1/M tokens, uncached input at \$10/M, and output at \$50/M. Token and cost shares use requests with reported cache usage. Cached input accounts for 97.4\% of all tokens and 72.9\% of API cost, while uncached input and output make up only 17.4\% and 9.7\% of cost respectively. Thus, although cached tokens cost 1/10$^{\text{th}}$ of the input price, the high volume of reused input in agentic workloads makes prefix cache hits a substantial component of total API cost.

\partitle{{Prefill concentrates in the first few steps.}}
Figure~\ref{fig:sess:growthsplit} shows that requests carry the most uncached input near the beginning of a session, while deeper requests increasingly reuse an already cached prefix. Median uncached input is about 10K tokens in the first few steps due to the long system prompt and repository exploration (Section~\ref{sec:bench}), but falls to around 1K and continues declining.
Meanwhile, the cached prefix grows from a few thousand tokens to hundreds of thousands, but sublinearly: it adds about 2.5K tokens per step over the first ten steps, and only about 330 per step after a hundred.
Output remains roughly constant at about 200 tokens per request. Early requests are therefore more prefill-heavy, whereas later requests are more cache-heavy.

\partitle{Tool history peaks and is pruned, while assistant history continues to grow.}
Figure~\ref{fig:sess:ctxbydepth} shows that context composition shifts substantially over the course of a session. Early steps are dominated by the system prompt and initial user input. Tool results then accumulate rapidly: assistant and tool history together grow from 32\% of context tokens at 10 steps to 92\% at 1K steps. However in longer sessions tool history peaks and subsequently declines, whereas assistant history continues to grow and eventually becomes the largest component. This divergence reflects a common harness policy: pruning older tool outputs while retaining assistant messages, including their tool calls.

\findingimpbox{
Agentic requests repeatedly reuse large and growing contexts while adding short new input and output tokens. Prefix-cache reads dominate coding-agent session costs.
}{
\textbf{Serving systems} should optimize the cost of serving prefix-cache hits. \textbf{Harnesses} should aim to reduce the number of steps rather than input per turn; \textbf{Users} should pay more attention to cache-read pricing.
}

\begin{table}[!tb]
  \centering
  \footnotesize
  \setlength{\tabcolsep}{4pt}
  \renewcommand{\arraystretch}{1.15}

  \caption{Example commands in each shell category, most frequent first.
  $*$ denotes a shell-command category, as in Table~\ref{tab:merged_share}. \vspace{-0.8em}}
  \label{tab:shell_commands}

  \begin{tabularx}{\columnwidth}{@{}lX@{}}
  \toprule
  \textbf{Category} & \textbf{Example commands} \\
  \midrule
  $*$Interpreter &
  \texttt{python}, \texttt{code},
  \texttt{node}, \texttt{npm run}, \texttt{php} \\

  $*$Search &
  \texttt{grep}, \texttt{sed}, \texttt{rg}, \texttt{find},
  \texttt{Select-String}, \texttt{awk}, \texttt{fd}, \texttt{jq} \\

  $*$File Ops &
  \texttt{ls}, \texttt{rm}, \texttt{ps},
  \texttt{cp}, \texttt{mkdir}, \texttt{Get-Content},
  \texttt{Get-ChildItem}\\

  $*$Git/VCS &
  \texttt{git diff}, \texttt{git log}, \texttt{git status},
  \texttt{git commit}, \texttt{git show} \\

  $*$Network &
  \texttt{ssh}, \texttt{curl}, \texttt{netstat}, \texttt{ss},
  \texttt{scp}, \texttt{Invoke-WebRequest} \\

  $*$Wait/Poll &
  \texttt{sleep}, \texttt{nohup} \\

  $*$Build/Test &
  \texttt{pytest}, \texttt{cargo test},
  \texttt{npx tsc}, \texttt{bun test},
  \texttt{dotnet build} \\

  $*$Packages &
  \texttt{pixi}, \texttt{pip},
  \texttt{cargo fmt}, \texttt{cargo clippy}, \texttt{uv pip} \\
  \bottomrule
  \end{tabularx}

\end{table}

\subsection{LLM and Tool Latency}
\label{sec:sessions:duration}

\partitle{Request latency is TTFT-bound, largely due to serving overheads.}
Figures~\ref{fig:sess:ttft-hitmiss} and~\ref{fig:sess:ttft-decode} break down TTFT and decode time for two externally routed models. We estimate pure prefill time from each model's throughput on cold long-context misses and subtract it from TTFT. The remaining time, labeled queueing, includes both queueing and other serving overheads.
Both models process prefill at roughly 8K tokens/s, while the median request contains fewer than 1K uncached tokens, making pure prefill typically less than 0.1\,s. As a result, serving overheads account for most of the roughly 4\,s median TTFT.
Requests generate only hundreds of output tokens, keeping median decode time to roughly 1--3\,s. Thus, serving overheads dominate request latency for these models. Although we show only two models, we observe the same pattern across all externally routed models.

\partitle{Most time is spent outside the LLM.}
Figure~\ref{fig:sess:composition} breaks session wall-clock time into prefill, decode, tool execution, and user idle time. We define user idle time as the time between the final response of one turn and the next user prompt. On average, user idle time accounts for 50.3\% of session time, followed by tool execution at 21.7\%, decode at 18.1\%, and prefill at 9.9\%. Decode dominates prefill because most requests are served by locally hosted models with little queueing and high prefix reuse. Together, tool execution and user idle time account for 72.0\% of session time. In Section~\ref{sec:caching:waits} we will show that user idle time is the biggest source of cache misses.

\partitle{Tool execution is the new bottleneck.}
While substantial effort has been devoted to improving LLM inference throughput, tool execution has emerged as the dominant bottleneck in agentic systems. Figure~\ref{fig:sess:whatif} quantifies the effect of independently doubling prefill, decode, and tool-execution throughput on end-to-end latency. With tool gaps capped at 15 minutes, doubling tool-execution throughput provides a 1.38$\times$ speedup, compared with speedups of only 1.09$\times$ and 1.16$\times$ from doubling prefill and decode throughput, respectively.

\findingimpbox{
Serving overheads such as queueing dominate per-request TTFT, whereas tool execution dominates active session time. User idle time dominates end-to-end session duration.
}{
\textbf{Serving systems} should jointly optimize routing and load balancing to preserve prefix reuse while minimizing queueing delays. \textbf{Hardware designers} should optimize for emerging tool-execution workloads. To shorten session duration, \textbf{harnesses} should select lower-latency tools, minimize the need for user intervention, and potentially request user clarification promptly and asynchronously.
}

\begin{figure*}[!t]
\centering

\makebox[\linewidth][c]{%
\begin{minipage}[t]{0.36\linewidth}
  \vspace{0pt}
  \centering
  \footnotesize
  \setlength{\tabcolsep}{2.5pt}
  \renewcommand{\arraystretch}{1.02}

  \resizebox{\linewidth}{!}{%
  \begin{tabular}{@{}lrrrrrrr@{}}
    \toprule
    & \multicolumn{5}{c}{\textbf{Share (\%)}}
      & \multicolumn{2}{c}{\textbf{Batched (\%)}} \\
    \cmidrule(lr){2-6} \cmidrule(l){7-8}
    \textbf{Category} & \textbf{Calls} & \textbf{Sess.} &
    \textbf{Tokens} & \textbf{Time} & \textbf{Fail} & \textbf{Same} & \textbf{Mixed} \\
    \midrule
    Read            &  16.3 &  68.2 &  33.9 &   7.2 &   1.0 &  23.9 &   5.5 \\
    Edit            &  12.2 &  55.5 &   3.8 &   5.6 &   2.1 &   8.1 &   1.3 \\
    Write           &   4.3 &  46.8 &   0.5 &   1.8 &   1.0 &   8.0 &   2.9 \\
    Browser         &   2.6 &  23.2 &   5.9 &   0.8 &   1.7 &  28.7 &   8.2 \\
    MCP             &   1.5 &   5.7 &   3.3 &   1.2 &   4.2 &  15.8 &   6.4 \\
    Subagent        &   0.4 &  10.4 &   0.8 &   2.0 &   1.5 &  29.8 &   6.5 \\
    Ask User        &   0.4 &  18.2 &   0.1 &   5.8 &   2.2 &   1.2 &   0.7 \\
    \addlinespace
    $*$Interpreter  &  12.4 &  60.9 &   8.6 &  16.9 &   5.0 &   2.7 &   3.0 \\
    $*$Search       &  11.2 &  56.7 &   7.5 &   6.9 &   1.9 &   4.8 &   6.8 \\
    $*$File Ops     &   9.0 &  70.6 &   7.6 &   6.9 &   3.3 &   9.7 &  14.2 \\
    $*$Network      &   3.7 &  31.2 &   2.5 &   2.7 &   6.3 &   5.7 &   5.2 \\
    $*$Git/VCS      &   3.6 &  28.2 &   2.4 &   3.3 &   2.2 &   6.7 &   7.7 \\
    $*$Wait/Poll    &   3.3 &  28.7 &   1.2 &  10.0 &   8.1 &   0.3 &   1.2 \\
    $*$Build/Test   &   2.5 &  18.9 &   1.1 &   4.7 &   3.6 &   1.2 &   4.0 \\
    $*$Packages     &   0.9 &  15.3 &   0.4 &   1.4 &   4.8 &   2.0 &   6.7 \\
    \addlinespace
    Other           &  15.6 &  80.8 &  20.4 &  22.9 &   5.5 &   9.0 &   5.6 \\
    \midrule
    \textbf{All} & \textbf{100.0} & \textbf{} & \textbf{100.0} & \textbf{100.0}
      & \textbf{3.3} & \textbf{10.0} & \textbf{5.5} \\
    \bottomrule
  \end{tabular}%
  }
\end{minipage}%

\hspace{0.015\linewidth}%
\begin{minipage}[t]{0.625\linewidth}
  \vspace{0pt}
  \centering

  \begin{subfigure}[t]{0.49\linewidth}
    \vspace{0pt}
    \centering
    \includegraphics[width=\linewidth]
      {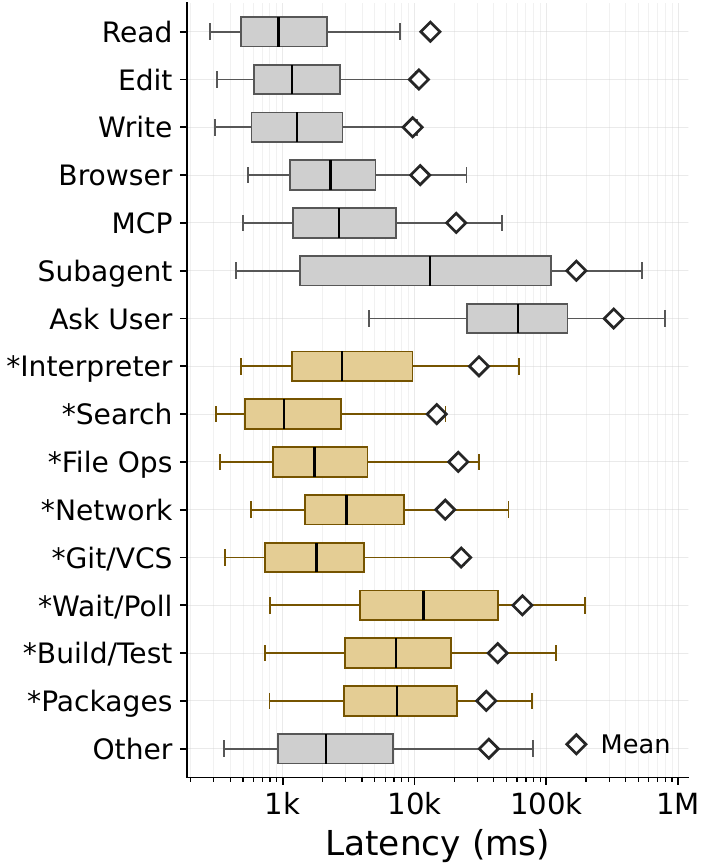}

    \vspace{-0.4em}
    \caption{Effective latency}
    \label{fig:tools:latencybox}
  \end{subfigure}%
  \hfill%
  \begin{subfigure}[t]{0.49\linewidth}
    \vspace{0pt}
    \centering
    \includegraphics[width=\linewidth]
      {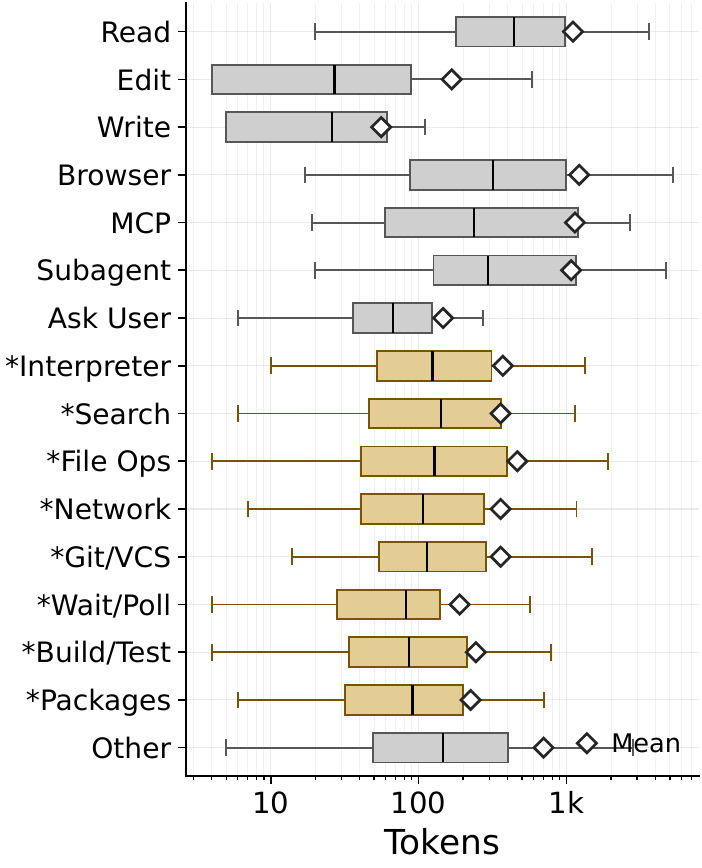}

    \vspace{-0.4em}
    \caption{Output tokens}
    \label{fig:tools:tokensbox}
  \end{subfigure}
\end{minipage}%
}

\vspace{0.4em}

\makebox[\linewidth][c]{%
\begin{minipage}[t]{0.36\linewidth}
  \vspace{0pt}
  \captionsetup{skip=0pt}
  \captionof{table}{
  Tool overview. $*$ denotes bash tools. Batched indicates how often a tool is batched with itself (same) or others (mixed) in one LLM response.
  }
  \label{tab:merged_share}
\end{minipage}%
\hspace{0.015\linewidth}%
\begin{minipage}[t]{0.625\linewidth}
  \vspace{0pt}
  \captionsetup{skip=0pt}
  \addtocounter{figure}{-1}
  \captionof{figure}{
      Tool categories differ substantially in both latency and output size. Boxes show the P5--P95 range, and diamonds denote the mean. (a) Effective tool-execution latency. (b) Number of tokens added to the context by tool execution.
    }
  \label{fig:tools:cost}
\end{minipage}%
}

\end{figure*}

\section{Tools}
\label{sec:tools}

Tool execution accounts for a substantial share of active session time, as agents autonomously invoke tools throughout each turn. In this section, we examine how agents use tools.
Agents have two types of tools: (1) native tools provided by the harness and (2) a bash tool that performs more diverse functions.
We normalize tool names across agents and bash by intended function.
For compound commands, we use the final command in the chain; for pipelines, we use the first command. Table~\ref{tab:merged_share} lists the resulting categories, and Table~\ref{tab:shell_commands} gives representative shell commands for each category.

We measure the \emph{effective latency} of tools as the elapsed time between when the LLM finishes a response and the tool result returns (excluding the estimated network round-trip time).

\subsection{Tool Overview}
\label{sec:tools:stats}

\partitle{Tool usage is concentrated in a small set of broadly used operations.}
Native tools account for 47\% of all tool calls, while shell commands account
for the remaining 53\%. Calls are concentrated in a few
categories, with \textsf{Read}, \textsf{Interpreter},
\textsf{Edit}, \textsf{Search}, and \textsf{File Ops} together accounting for
over 60\% of calls. These categories are also widely used across sessions,
with \textsf{File Ops} appearing in 71\% of sessions and \textsf{Read},
\textsf{Interpreter}, and \textsf{Search} each appearing in roughly 60\%.
In contrast, more specialized categories such as \textsf{Browser},
\textsf{MCP}, \textsf{Ask User}, and \textsf{Subagent} account for fewer calls
and appear in fewer sessions. For example, \textsf{MCP} and
\textsf{Subagent} appear in only 5.7\% and 10.4\% of sessions, respectively.

\partitle{Tool frequency hides large differences in cost and execution behavior.}
Call frequency can differ substantially from result-token and wait-time share.
\textsf{Read}, for example, accounts
for 34\% of all result tokens despite representing only 16\% of calls, while
\textsf{Interpreter} contributes 17\% of total tool wait time from 12\% of
calls. The gap is even larger for some infrequent operations, where
\textsf{Ask User} represents only 0.4\% of calls but contributes 5.8\% of
total tool wait time. Tool categories also differ in how reliably and how
concurrently they execute. Failure rates are low for common native tools such
as \textsf{Read} and \textsf{Write}, but higher for environment-dependent
operations such as \textsf{Wait/Poll}, \textsf{Network}, and
\textsf{Interpreter}. Likewise, \textsf{Read}, \textsf{Browser}, and
\textsf{Subagent} are more often issued in batches, whereas most shell commands
are issued serially.

\partitle{Most tool operations are fast with a very long tail.}
Figure~\ref{fig:tools:latencybox} shows effective latency across tool
categories. Local repository operations such as \textsf{Read}, \textsf{Edit},
\textsf{Search}, and \textsf{File Ops} are generally fast, with median
latencies between 0.9 and 1.7\,s. Execution-oriented operations take
longer, with median latency reaching 2.8\,s for \textsf{Interpreter} and
7.2\,s for \textsf{Build/Test}. \textsf{Wait/Poll} is slower still at
11.7\,s as it explicitly waits for ongoing work to complete.
Coordination operations have the highest typical latency, with \textsf{Subagent}
taking a median of 13\,s, while \textsf{Ask User} reaches minutes. These distributions are also strongly long-tailed. Even fast operations such
as \textsf{Read} have a mean latency of 13.2\,s despite a median below one second, while \textsf{Interpreter} rises from a 2.8\,s median to a 30.8\,s mean. Part of this tail may come from commands that require human approval under certain harness or user configurations. The same pattern is more pronounced for slower operations, with \textsf{Subagent} and \textsf{Ask User} operations reaching 8.9 and 13.3 minutes at P95, respectively.

\begin{table}[!tb]
  \centering
  \footnotesize
  \renewcommand{\arraystretch}{1.06}

  \caption{Tool-call batching is widely used across sessions, but most requests issue only one tool call. Subagent use is uncommon. Most subagent calls spawn one child, and one-third return asynchronously.}

  \begin{subtable}[t]{0.46\linewidth}
    \centering
    \setlength{\tabcolsep}{2pt}
    \begin{tabular}{@{}llr@{}}
    \toprule
        \textbf{Metric} & \textbf{Category} & \textbf{Share (\%)} \\
    \midrule
        Sessions   & Batched & 66.9 \\
                   & Unbatched & 33.1 \\
    \midrule
        Tool calls & 1 call & 84.5 \\
        (per req.) & 2 calls & 8.7 \\
                   & 3 calls & 3.5 \\
                   & 4+ calls & 3.3 \\
    \midrule
        Batch mix  & Same tool & 71.3 \\
                   & Mixed & 28.7 \\
    \bottomrule
    \end{tabular}
    \caption{Batching profile}
    \label{tab:batch_profile}
  \end{subtable}%
  \hfill%
  \begin{subtable}[t]{0.52\linewidth}
    \centering
    \setlength{\tabcolsep}{2pt}
    \begin{tabular}{@{}llr@{}}
    \toprule
        \textbf{Metric} & \textbf{Category} & \textbf{Share (\%)} \\
    \midrule
        Sessions & No subagents & 89.6 \\
                 & Uses subagents & 10.4 \\
    \midrule
        Fan-out  & 1 spawn & 80.6 \\
        (per req.) & 2 spawns & 9.2 \\
                 & 3 spawns & 5.1 \\
                 & 4+ spawns & 5.2 \\
    \midrule
        Fan-in   & Synchronous & 67.0 \\
                 & Asynchronous & 33.0 \\
    \bottomrule
    \end{tabular}
    \caption{Subagent profile}
    \label{tab:delegation_profile}
  \end{subtable}

  \vspace{-2em}
\end{table}

\partitle{Read and external tools drive context growth.}
Figure~\ref{fig:tools:tokensbox} shows substantial differences in result size
across tool categories. \textsf{Read} produces the largest output, with
a median of 441 tokens, and accounts for 33.9\% of all result tokens despite
representing only 16.3\% of calls. External and delegated operations also return large outputs, with \textsf{Browser} and \textsf{MCP} typically returning around 240--320 tokens, while \textsf{Subagent} has a median of 295 tokens. In contrast, mutation operations such as \textsf{Edit} and \textsf{Write} return much less content, with medians below 50 tokens. Result sizes are also strongly long-tailed, with mean outputs reaching roughly 1K tokens for several categories and P95 values of several thousand tokens.

\findingimpbox{
Tool latency and result size show distinct characteristics by category, which may provide useful signals for scheduling and prefix-cache management. However, both also vary substantially within each category, making tool type alone a weak predictor.
}{
\textbf{Serving systems} may combine category with historical user- and tool-specific behavior to guide serving decisions.
\textbf{Harnesses} should be co-designed with serving engines to provide hints on tool-call duration.
}

\begin{figure}[!tb]
    \centering
    \begin{subfigure}[b]{0.49\columnwidth}
        \includegraphics[width=\linewidth]{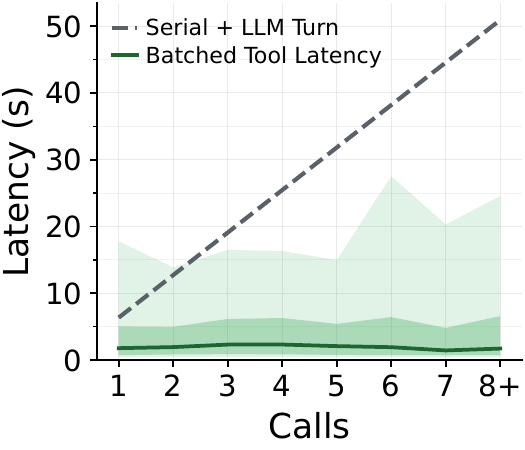}
        \caption{Latency by step}
        \label{fig:tools:stepcost}
    \end{subfigure}
    \hfill
    \begin{subfigure}[b]{0.49\columnwidth}
        \includegraphics[width=\linewidth]{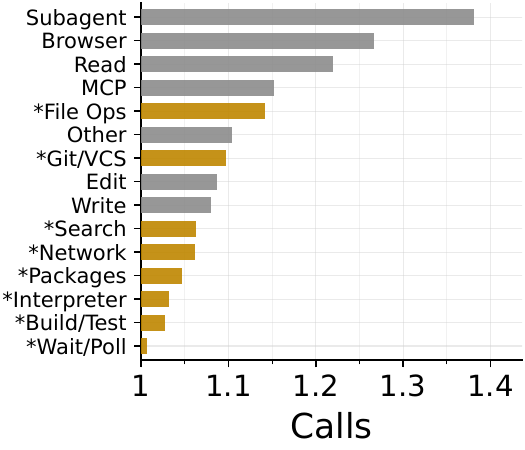}
        \caption{Calls per request}
        \label{fig:tools:callsper}
    \end{subfigure}
    \vspace{-0.5 em}
    \caption{
    (a) Serial latency grows with the number of calls, while batched latency remains nearly flat. (b) \textsf{Subagent}, \textsf{Browser}, and \textsf{Read} are batched most frequently.
    }
    \vspace{-1.0 em}
    \label{fig:tools:batching}
\end{figure}

\subsection{Tool Parallelism}
\label{sec:tools:parallel}

Models today can issue one or more tool calls in the same response, or delegate work to subagents.

\partitle{Tool batching reduces latency.}
Figure~\ref{fig:tools:stepcost} compares the time to complete multiple tool calls when they are issued in one batch versus serially. With serial execution, each additional tool call requires another request (LLM response time and tool execution time) before the next tool call can be issued, so completion time is projected to grow roughly linearly. In contrast, batched completion time remains nearly flat as batch width grows, with P90 latency of 14--28\,s across various degrees of parallelism.

\partitle{Tool batching is mostly used for read-only native tools.}
Table~\ref{tab:batch_profile} shows that 84.5\% of requests issue only one tool call.
Large batches are rare, as requests issuing batches of four or more tool calls account for only 3\% of all tool calling requests.
Nevertheless, 67\% of sessions use batching at least once, so batching is common across sessions even though most tool calls remain serial. Among batched requests, 71\% contain repeated calls to the same tool rather than a mix of different tools. Batching also varies by tool category.
Figure~\ref{fig:tools:callsper} and Table~\ref{tab:merged_share} show that \textsf{Subagent}, \textsf{Browser}, \textsf{Read}, and \textsf{MCP} are batched most often. In contrast, state-changing native tools such as \textsf{Edit} and \textsf{Write} are rarely batched together. Shell calls also show little batching, as a single invocation can effectively batch by composing multiple commands using pipes.

\begin{figure}[!tb]
    \centering
    \begin{subfigure}[b]{0.49\columnwidth}
        \includegraphics[width=\linewidth]{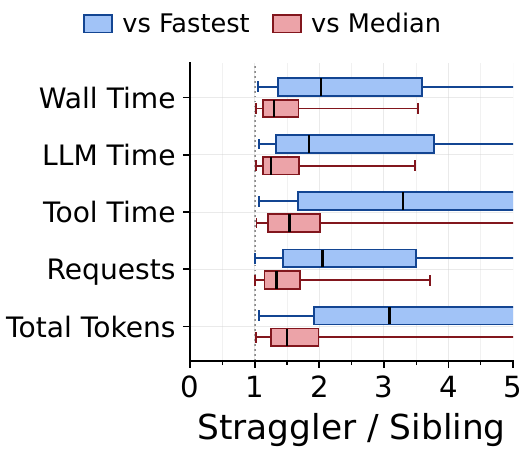}
        \caption{Imbalance by metric}
        \label{fig:tools:straggler}
    \end{subfigure}
    \hfill
    \begin{subfigure}[b]{0.49\columnwidth}
        \includegraphics[width=\linewidth]{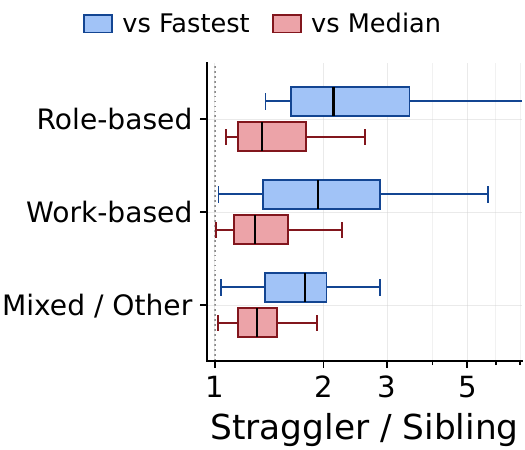}
        \caption{Wall-time imbalance by work}
        \label{fig:tools:subcause}
    \end{subfigure}
    \vspace{-0.5 em}
    \caption{
    Straggler imbalance in synchronous subagent fan-out. (a) The slowest sibling is typically about $2\times$ slower than the fastest, with the largest gap in tool time. (b) Role-based fan-outs exhibit greater wall-time imbalance than work-based and mixed fan-outs.
    }
    \vspace{-1.0 em}
    \label{fig:tools:subagents}
\end{figure}

\begin{figure*}[!t]
    \centering
    \begin{subfigure}[b]{0.24\textwidth}
        \includegraphics[width=\linewidth]{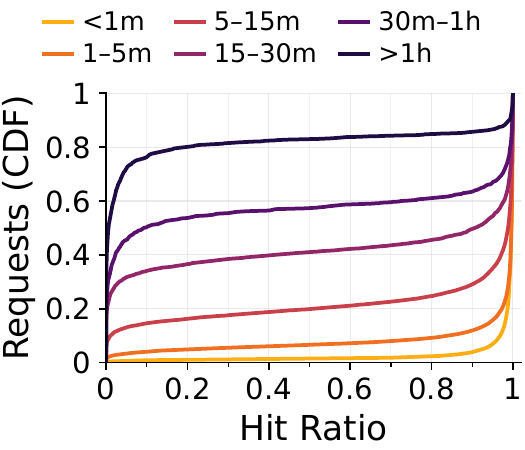}
        \caption{Hit CDF by gap bin}
        \label{fig:kv:hitbin}
    \end{subfigure}
    \hfill
    \begin{subfigure}[b]{0.24\textwidth}
        \includegraphics[width=\linewidth]{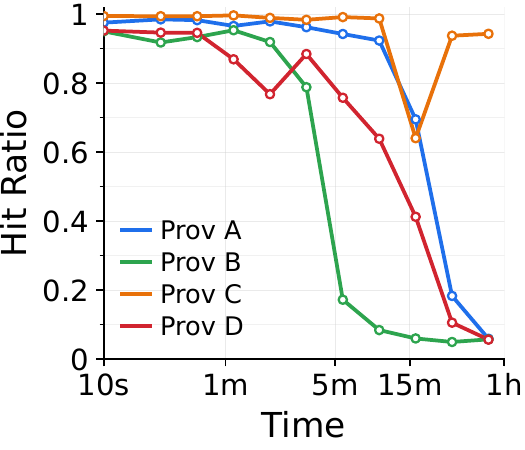}
        \caption{Retention by provider}
        \label{fig:kv:provider}
    \end{subfigure}
    \hfill
    \begin{subfigure}[b]{0.24\textwidth}
        \includegraphics[width=\linewidth]{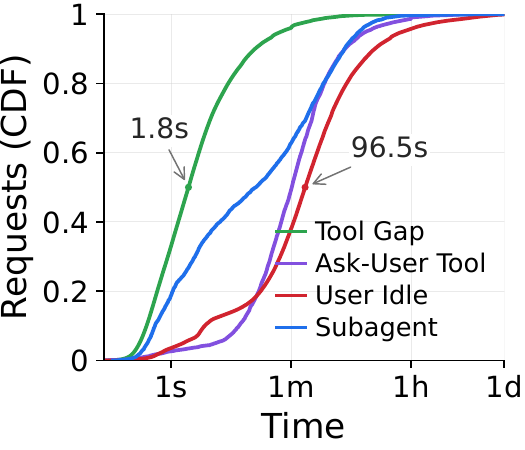}
        \caption{Gap CDF by cause}
        \label{fig:kv:gaps}
    \end{subfigure}
    \hfill
    \begin{subfigure}[b]{0.24\textwidth}
        \includegraphics[width=\linewidth]{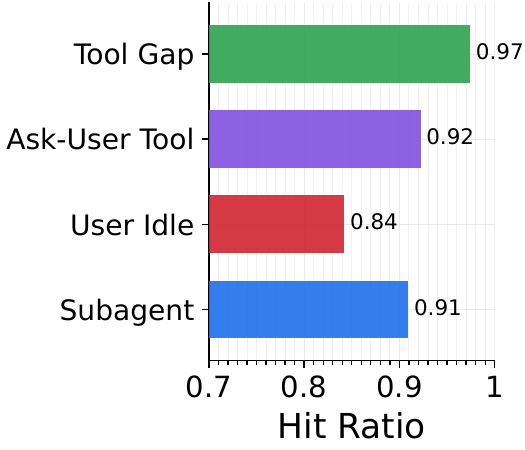}
        \caption{Mean hit ratio by cause}
        \label{fig:kv:hitcause}
    \end{subfigure}
    \vspace{-0.5 em}

    \caption{
    Prefix reuse falls as inter-request gaps grow. (a) Short gaps preserve most of the cached prefix, while longer gaps are associated with more misses. (b) Prefix retention varies across providers, ranging from minutes to beyond an hour. (c) Ordinary tool gaps are typically short, while user idle time, Ask User tools, and subagent execution introduce longer gaps. (d) Cache loss is more common after these longer gaps.
    }
    \vspace{-1.0 em}
    \label{fig:kv:waits}
\end{figure*}

\partitle{Subagents are uncommon and typically invoked synchronously.}
Only 10.4\% of sessions use subagents, and most subagent calls spawn a single child rather than multiple children in parallel.
Of these calls, 67.0\% are synchronous: the parent blocks until the child finishes and receives only the final result, limiting context growth in the parent. The remaining 33.0\% are asynchronous, allowing the parent to continue while the child runs, but requiring additional coordination to track and collect its result.

\partitle{Subagents have a straggler problem.}
Synchronous subagents are often limited by stragglers. Figure~\ref{fig:tools:straggler} shows that the slowest sibling often takes 50\% longer than the median sibling and more than 5$\times$ as long as the fastest.
Differences in tool-execution time account for most of this imbalance. Figure~\ref{fig:tools:subcause} further shows that role-based fan-outs (e.g., reviewer, editor, and security experts) are more imbalanced than work-based fan-outs (e.g., assigning each subagent one file to work with).
Because roles can require substantially different amounts of tool work, they produce greater execution-time imbalance.

\findingimpbox{
Parallel tool calls significantly speed up agent progress; however, most tool calls today are issued serially.
Most subagents run synchronously, so variation in their execution times causes severe straggler delays.
}{
\textbf{Agent harnesses} should exploit parallelism more aggressively, both by issuing independent tool calls concurrently and by encouraging the use of the shell to compose commands. They should also schedule subagents intelligently to mitigate stragglers, e.g., by launching heavy subagents first. \textbf{Serving systems} and \textbf{harnesses} should be co-designed to coordinate subagent execution and model serving to reduce end-to-end latency caused by stragglers.
}

\section{Prefix Caching}
\label{sec:caching}

Prefix caching is a key serving primitive for agentic workloads as it
avoids repeated prefill work over long contexts. In this
section, we first analyze hit ratios and how reuse changes with idle time in production.
We then characterize how context mutations reduce reuse, the tradeoff between storage overhead and retention time
for both providers and consumers, and whether session-level signals can help guide storage and retention time.

\subsection{Production System}
\label{sec:caching:waits}
We first examine how long cached prefixes remain available between consecutive
LLM requests in production. For each request, we measure the inter-request gap since the preceding request and its hit ratio.
We separate inter-request gaps into four categories: \emph{Tool Gap} for ordinary tool execution,
\emph{Ask User} for tools that explicitly request user input, \emph{User Idle} for user idle time between turns, and \emph{Subagent} for
delegated subagent execution.

\begin{figure}[!tb]
  \centering
  \begin{minipage}[t]{0.49\columnwidth}
    \vspace{0pt}
    \centering
    \scriptsize
    \setlength{\tabcolsep}{1.5pt}
    \renewcommand{\arraystretch}{0.98}
    \begin{tabular}{@{}lrrr@{}}
      \toprule
      \textbf{Transition} & \textbf{Steps} & \textbf{Sess.} & \textbf{Prefill} \\
                          & \textbf{(\%)}  & \textbf{(\%)}  & \textbf{(\%)} \\
      \midrule
      Append                        & 96.00 & 43.6 & 37.5 \\
      \midrule
      \textbf{Mutation}             & \textbf{4.00} & \textbf{56.4} & \textbf{62.5} \\
      \quad Injection               & 0.96 & 17.1 &  7.4 \\
      \quad System prompt           & 0.74 & 20.3 & 26.9 \\
      \quad Tool definitions        & 0.40 & 21.4 & 13.9 \\
      \quad Dropped turns           & 0.36 &  6.5 &  5.3 \\
      \quad Compaction              & 0.04 &  3.7 &  0.6 \\
      \quad Tool result drop        & 0.51 &  5.9 &  3.2 \\
      \quad Other                   & 1.00 & 14.5 &  5.2 \\
      \bottomrule
    \end{tabular}

  \end{minipage}%
  \hfill
  \begin{minipage}[t]{0.48\columnwidth}
    \vspace{0pt}
    \centering
    \includegraphics[width=\linewidth]{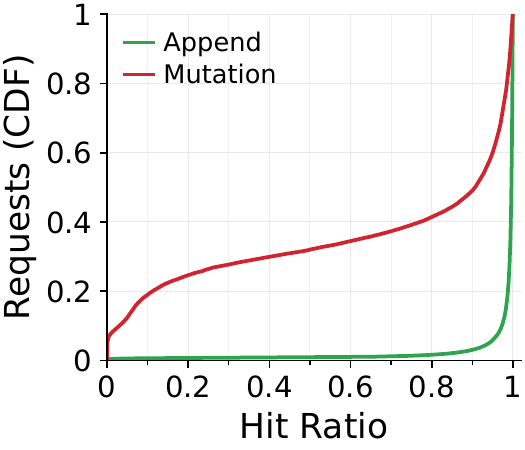}
  \end{minipage}

  \vspace{0.3em}

  \begin{minipage}[t]{0.50\columnwidth}
    \vspace{0pt}
    \captionsetup{skip=0pt}
    \captionof{table}{Context mutations by cause under infinite retention. Mutations cause a substantial amount of new prefill.}
    \label{tab:mutation_causes}
  \end{minipage}%
  \hfill
  \begin{minipage}[t]{0.46\columnwidth}
    \vspace{0pt}
    \captionsetup{skip=0pt}
    \captionof{figure}{Context mutations break reuse: the hit ratio on the step
    after a mutation is far below the step after an append.}
    \label{fig:kv:hitafter}
  \end{minipage}
  \vspace{-1.0em}
\end{figure}

\partitle{Cache retention times vary widely across providers.} Figure~\ref{fig:kv:hitbin} groups requests by the inter-request gap. Prefix reuse remains high when requests arrive within one minute. The hit ratio declines as the gap grows, to around 58\% at 15--30 minutes and only 18\% beyond an hour. However, this aggregate hides substantial differences in how long providers retain
cached prefixes. Figure~\ref{fig:kv:provider} compares retention across providers
serving the same open-weight models. As the reuse interval increases, hit ratios decline at different rates: Provider D falls below a 50\% median hit ratio after 15 minutes and Provider B after 30 minutes, whereas Provider A still maintains a high hit ratio near
one hour. The shape of the decline also differs: some providers exhibit sharp
drops at particular intervals, which may reflect time-based retention, while
others lose reuse more gradually, which may reflect load-dependent eviction. \textit{Provider retention is therefore an important hidden driver of cache misses and user cost}, as the underlying retention mechanism is often opaque to users.

\partitle{Cache reuse drops most after longer user waits.}
Figure~\ref{fig:kv:gaps} shows the latency distribution across different
sources of inter-request gaps. Most gaps come from routine tool execution, where
tool calls account for 92.7\% of inter-request gaps and have a median duration
of only 1.8\,s. In contrast, Ask User tools, subagent execution, and user turns
pause the session for substantially longer. Their tails are much longer, where
ordinary tool gaps extend to 17.2\,s, compared with 6.3 minutes for Ask User
calls, 6.2 minutes for subagents, and 17.4 minutes for user turns at P90.
Figure~\ref{fig:kv:hitcause} shows how these longer pauses translate into cache
misses. Ordinary tool calls maintain a high mean hit ratio of 97.5\%, while
reuse declines across Ask User calls, subagents, and especially user idle
periods, reaching only 84\% on average. Current retention policies thus already capture most reuse within LLM--tool loops; the remaining challenge is preserving reuse across longer and more variable user gaps.

\findingimpbox{
Agentic sessions are bursty, with short inter-request gaps during LLM--tool loops and long gaps when control returns to the user or a subagent, triggering misses.
}{
\textbf{Serving systems} should treat the session as the management unit for KV-cache retention and prioritize retention during active loops. \textbf{Harnesses} can expose activity hints to guide retention, such as when a user is unlikely to return for eviction or offloading, or when a session resumes for prefetching or eager prefill. \textbf{Users} should measure the hidden retention time when comparing providers.
}

\subsection{Context Mutation}
\label{sec:caching:mutation}

Agent contexts are often assumed to grow monotonically, with each request appending new content to the prior context. However, we find that in practice, agent harnesses frequently modify earlier context in ways that break prefix reuse. We compare consecutive requests within a session and classify a transition as an \emph{append} when the previous context is preserved and new content is added, and as a \emph{mutation} otherwise.

\partitle{Context mutations are rare per step but common over a session.}
Most steps simply extend the existing context, but harnesses periodically rewrite, truncate, or compact earlier context. Table~\ref{tab:mutation_causes} shows mutations account for only 4.0\% of step transitions, yet are common within a session, with 56.4\% of sessions containing at least one mutation, and every cause appears in more than roughly 5\% of sessions. They are usually triggered by user input, as user steps account for only 6.4\% of all steps but 35.4\% of mutated steps, suggesting that harnesses often perform mutation upon a new user turn. Figure~\ref{fig:kv:hitafter} shows substantially lower hit ratios after mutations than after append-only steps, as they invalidate a large portion of cached tokens. Table~\ref{tab:mutation_causes} quantifies the resulting new prefill tokens assuming infinite retention, showing that mutations are a major cause of recomputation, contributing 62\% of new prefill tokens.

\begin{figure}[!tb]
    \centering
    \begin{subfigure}[b]{0.49\columnwidth}
        \includegraphics[width=\linewidth]{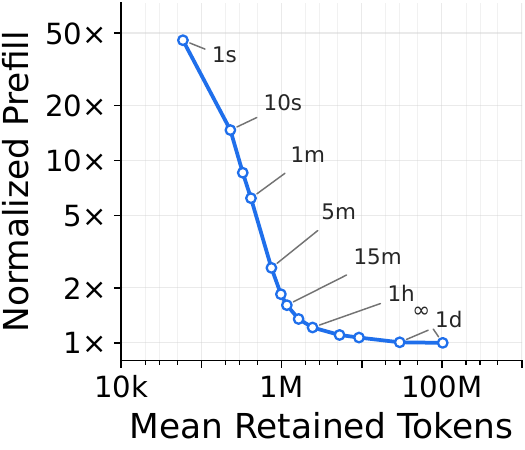}
        \caption{Prefill vs.\ storage}
        \label{fig:kv:paretoprefill}
    \end{subfigure}
    \hfill
    \begin{subfigure}[b]{0.49\columnwidth}
        \includegraphics[width=\linewidth]{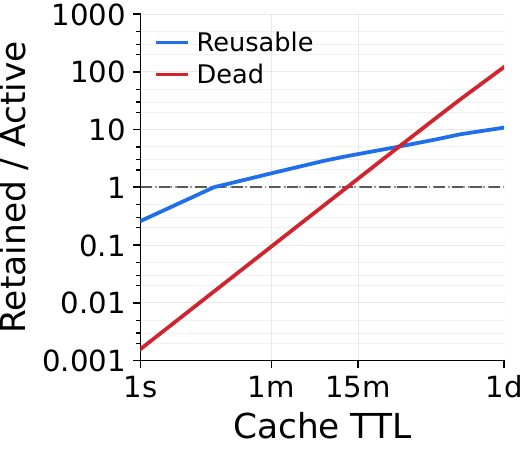}
        \caption{Retained over active tokens}
        \label{fig:kv:overpinned}
    \end{subfigure}
    \vspace{-0.5 em}
    \caption{
    Longer retention reduces prefill but increases storage overhead. (a) New prefill remains 60.9\% above the floor at 15 minutes, and about 1\% above at one day. (b) Reusable blocks grow slowly with TTL, while dead blocks dominate at long retention and reach about $120\times$ the active blocks at one day.
    }
    \vspace{-1em}
    \label{fig:kv:retention}
\end{figure}

\partitle{Context mutations vary widely in cause and severity.} Table~\ref{tab:mutation_causes} groups mutations into five common causes. The
most common cause is \emph{context injection}, where harnesses attach runtime state,
such as environment information or instructions to
later user messages, but strip them later and move them to a new user turn. These changes occur late in the prompt, so they are
frequent but usually add limited new prefill. In contrast,
\emph{system-prompt rewrites} occur less often per step but cost more, and they
occur in more sessions, in 20.3\% of sessions versus 17.1\% for injection. Harnesses may rewrite the system prompt to update
permissions, tool definitions, operating modes such as editor, planning, or
review mode, or environment information. Because these changes occur near the
beginning of the prompt, they invalidate most of the cached prefix. Harnesses also mutate context to manage its size. \emph{History truncation} drops
older turns using a rolling context window, while \emph{context compaction}
replaces older history with a shorter summary. They occur at similar rates,
each in about 6\% of sessions, but compaction introduces more fresh prefill
as it rewrites a larger portion of the earlier context. \emph{Tool-result mutations} arise when harnesses prune old tool outputs,
update long-running tool results with progress information, or re-serialize
structured outputs such as JSON, causing
unnecessary cache misses.

\findingimpbox{
Context mutation is common in agentic sessions, invalidating otherwise reusable prefixes and causing substantial new prefill. Some mutations are intentional, such as environment injection and compaction, while others result from avoidable changes such as re-serialization.
}{
\textbf{Agent harnesses} should preserve stable prefixes by placing volatile state later in the prompt and serializing repeated state deterministically. They should batch mutations into fewer, less frequent updates and quantify their associated cost. \textbf{Users} should use these signals to assess how efficiently a harness manages context.
}

\subsection{Prefix Retention Tradeoffs}
\label{sec:caching:sim}
\label{sec:caching:ttlonly}
We next ask how long the KV cache should retain prefixes after a request
completes. We replay the reconstructed request stream through a simulated prefix
cache with varying time-to-live (TTL) values, using hashed 16-token blocks.

\begin{figure}[!tb]
    \centering
    \begin{subfigure}[b]{0.49\columnwidth}
        \includegraphics[width=\linewidth]{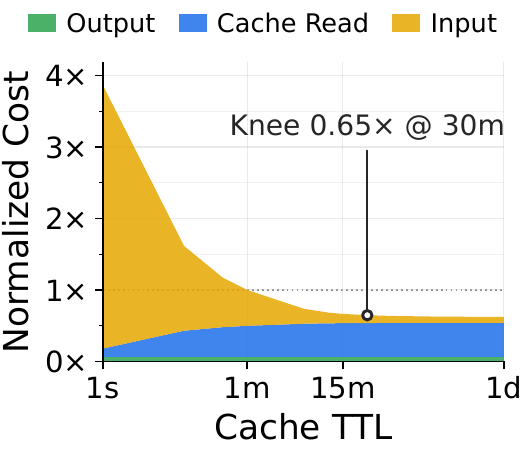}
        \caption{API cost}
        \label{fig:kv:bill}
    \end{subfigure}
    \hfill
    \begin{subfigure}[b]{0.49\columnwidth}
        \includegraphics[width=\linewidth]{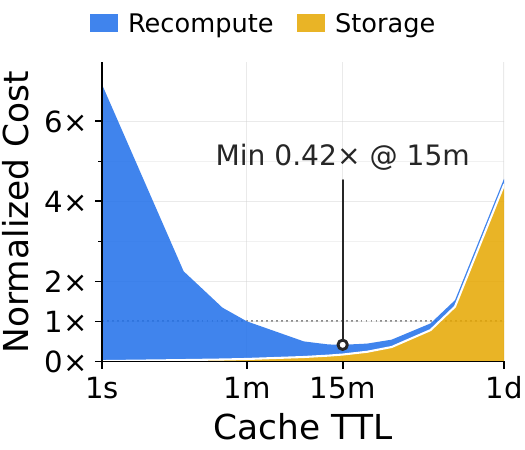}
        \caption{Infrastructure cost}
        \label{fig:kv:servecost}
    \end{subfigure}
    \vspace{-0.8 em}
    \caption{
    Longer retention reduces API cost by avoiding recomputation. Cost is normalized to a 1-minute TTL. (a) Most savings are captured within 30 minutes, at 0.65$\times$. (b) Infrastructure cost reaches its minimum of 0.42$\times$ at 15 minutes, after which the added storage overhead outweighs further recomputation savings.
    }
    \vspace{-1.0 em}
    \label{fig:kv:economics}
\end{figure}

\partitle{One day of retention approaches minimum prefill, but at considerable storage overhead.}
Figure~\ref{fig:kv:paretoprefill} shows the tradeoff between retention time and new prefill. Short retention frequently evicts prefixes before reuse, causing substantial recomputation. At 15 minutes, retention captures much of the available reuse, but new prefill remains 60.9\% above the infinite-retention floor. Approaching minimum prefill requires much longer retention, with prefill falling to 35\% at 30 minutes, 21\% at one hour, 7\% at six hours, and about 1\% at one day. This comes with substantial storage overhead, with the mean storage overhead growing to 2.1$\times$ at one hour and 25.6$\times$ at one day compared to the 15-minute overhead. Figure~\ref{fig:kv:overpinned} shows where this additional storage goes. We classify retained blocks into \emph{reusable} blocks that will be reused
and \emph{dead} blocks that will never be reused because the session has ended or the context has changed. At short retention times, both remain modest. As retention increases, however, dead blocks grow much faster than reusable blocks and eventually dominate storage. Thus, naively extending retention increasingly spends storage on unusable blocks, motivating policies that selectively retain reusable prefixes.

\partitle{API cost flattens around 30 minutes, while infrastructure cost is minimized at 15 minutes.} We estimate KV cache retention costs from both user API and infrastructure perspectives. For API cost, we assume \$10/M uncached input tokens, \$1/M cached input tokens, and \$50/M output tokens, following Claude Fable 5 pricing~\cite{anthropic_pricing_2026}.
For infrastructure cost, we model recomputation at \$1/M tokens and storage at \$30/M token-days, based on AWS DRAM pricing and a 320\,KB/token KV footprint for a 70B GQA model in FP16. Under these assumptions, Figure~\ref{fig:kv:bill} shows that API cost drops rapidly as the retention time increases to 15 minutes and then largely flattens. At 30 minutes, the cost is already within 4\% of its minimum. Figure~\ref{fig:kv:servecost} shows the corresponding infrastructure tradeoff. However, long retention still provides diminishing returns as increasingly more storage is spent on storing dead blocks.

\begin{figure}[!tb]
    \centering
    \begin{subfigure}[b]{0.49\columnwidth}
        \includegraphics[width=\linewidth]{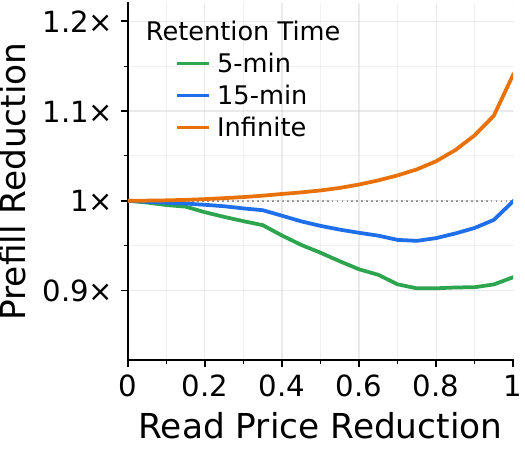}
        \caption{Prefill reduction}
        \label{fig:kv:codesign:prefill}
    \end{subfigure}
    \hfill
    \begin{subfigure}[b]{0.49\columnwidth}
        \includegraphics[width=\linewidth]{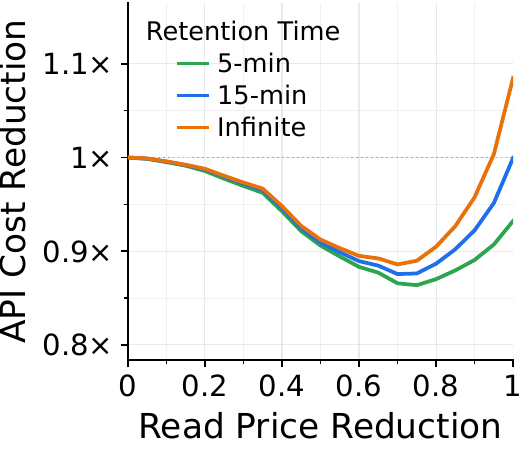}
        \caption{API cost reduction}
        \label{fig:kv:codesign:cost}
    \end{subfigure}
    \vspace{-0.5 em}

    \caption{
    Lowering cache-read prices to reduce context mutations does not necessarily reduce prefill or API cost as contexts become longer and misses become more expensive.
    We assume harnesses reduce mutations linearly as cache reads become cheaper, varying retention times and compare against today's repriced token volume.
    }
    \vspace{-1.0em}
    \label{fig:kv:codesign}
\end{figure}

\partitle{Lowering cache-read prices to reduce context mutations does not necessarily reduce user cost.}
Agent harnesses often mutate context to reduce its size and lower cost, but doing so breaks prefix reuse and introduces fresh prefill. Lower cache-read prices may therefore encourage harnesses to retain more context and perform fewer mutations.
We model this by linearly reducing context-reducing mutations as cache-read prices fall from \$1/M tokens to zero. When a reduction is removed, the prior context is preserved, allowing histories to grow up to the 1M-token context limit. Figure~\ref{fig:kv:codesign:prefill} shows the resulting prefill relative to today's harness behavior. Under infinite retention, fewer reductions preserve prefix reuse and reduce fresh prefill by up to 14\%. With finite retention, however, longer contexts make cache misses more expensive. When reductions are largely eliminated, prefill instead increases by roughly 10\% with 15-minute retention and 15\% with 5-minute retention.

Figure~\ref{fig:kv:codesign:cost} shows a similar result for API cost. Forcing stricter prefix reuse retains more context, which increases the number of cached tokens reread. Even with infinite retention, this additional read volume outweighs the savings from reduced prefill until cache-read prices fall to roughly \$0.05/M tokens. With finite retention, miss-induced prefill eliminates the savings entirely, even when cache reads are free. Thus, context reduction serves an important role in bounding both cache-read volume and miss-induced recomputation as context grows. This also implies that stateful LLM APIs~\cite{openai_responses_api,vllm_agentic_api} should provide context-management mechanisms such as compaction to bound context growth and serving cost.

\begin{figure}[!tb]
    \centering
    \begin{subfigure}[b]{0.49\columnwidth}
        \includegraphics[width=\linewidth]{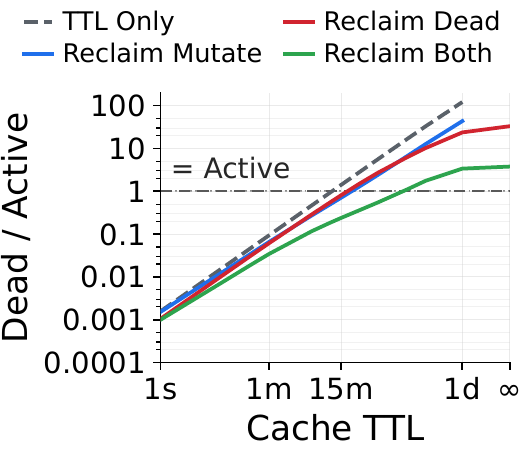}
        \caption{Dead blocks over active}
        \label{fig:kv:reclaimdead}
    \end{subfigure}
    \hfill
    \begin{subfigure}[b]{0.49\columnwidth}
        \includegraphics[width=\linewidth]{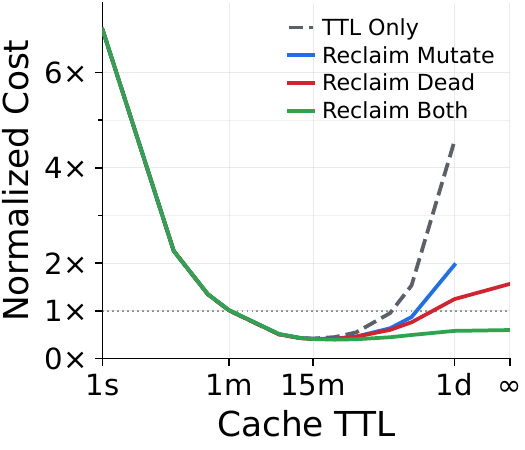}
        \caption{Infrastructure cost}
        \label{fig:kv:reclaimcost}
    \end{subfigure}
    \vspace{-0.5 em}
    \caption{
    Session-level signals reclaim dead blocks invalidated by context mutations or left behind by completed sessions before their TTL expires. Reclaiming both sources helps on both counts in simulation. (a) Dead blocks fall by about $36\times$ at a one-day TTL. (b) Infrastructure cost stays low even at long TTLs.
    }
    \vspace{-1.5em}
\end{figure}

\begin{figure*}[!tb]
    \centering
    \begin{subfigure}[b]{0.19\textwidth}
        \includegraphics[width=\linewidth]{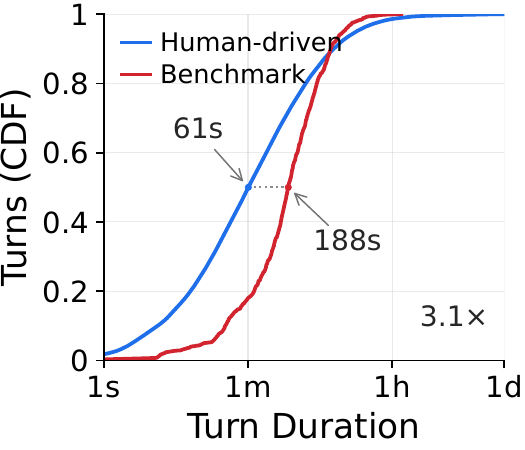}
        \caption{Turn duration}
        \label{fig:bench:turndur}
    \end{subfigure}
    \hfill
    \begin{subfigure}[b]{0.19\textwidth}
        \includegraphics[width=\linewidth]{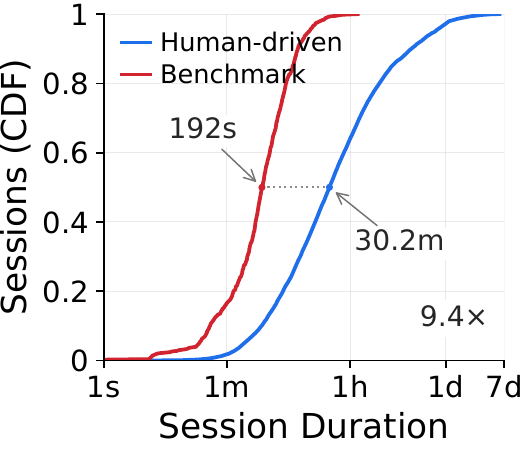}
        \caption{Session duration}
        \label{fig:bench:sessdur}
    \end{subfigure}
    \hfill
    \begin{subfigure}[b]{0.19\textwidth}
        \includegraphics[width=\linewidth]{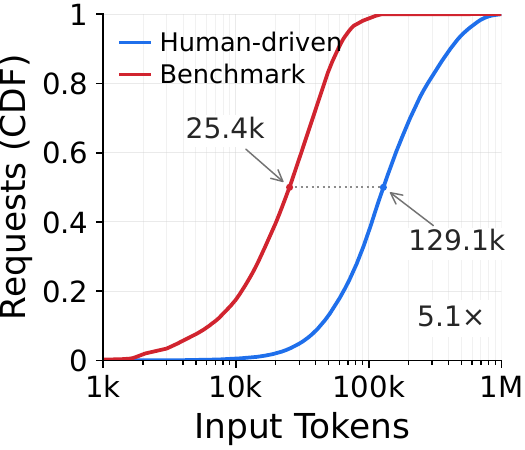}
        \caption{Input per request}
        \label{fig:bench:input}
    \end{subfigure}
    \hfill
    \begin{subfigure}[b]{0.19\textwidth}
        \includegraphics[width=\linewidth]{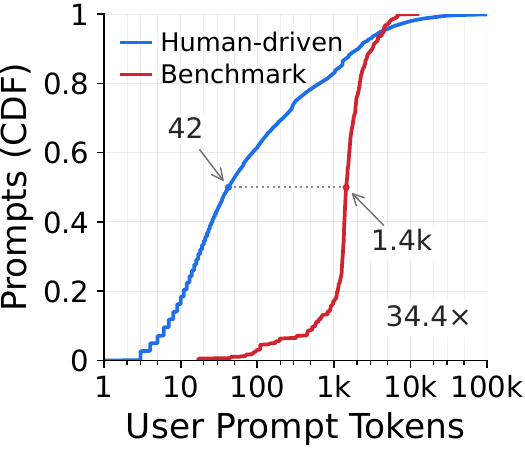}
        \caption{User prompt size}
        \label{fig:bench:prompt}
    \end{subfigure}
    \hfill
    \begin{subfigure}[b]{0.19\textwidth}
        \includegraphics[width=\linewidth]{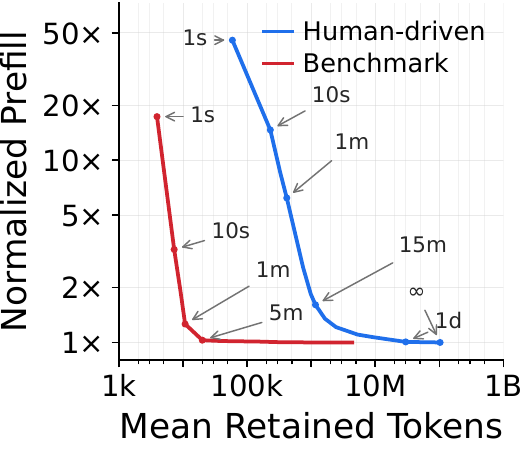}
        \caption{Prefill vs.\ storage}
        \label{fig:bench:prefill}
    \end{subfigure}
    \vspace{-0.5 em}
    \caption{
    Benchmark replay and production sessions stress serving systems differently. (a) SWE-Bench has longer uninterrupted single-turn execution. (b) Production sessions span multiple turns and last longer overall. (c) Production sessions accumulate larger contexts. (d) SWE-Bench prompts are longer and more uniform, whereas production prompts are shorter and more variable. (e) Five minutes of retention brings SWE-Bench prefill within 3\% of its infinite-retention floor; production first reaches this range at one day among the evaluated TTLs.
    }
    \vspace{-1.0 em}
    \label{fig:bench:compare}
\end{figure*}

\partitle{Session-level lifecycle signals reclaim dead KV blocks and make long retention practical.}
Longer prefix retention turns KV caching into a memory-management problem:
blocks from completed sessions and context mutations remain allocated until
their TTL expires, even when they will never be reused. This resembles a memory
leak, where harnesses effectively allocate KV blocks without providing an
explicit \texttt{free()}. We evaluate whether simple lifecycle signals can
enable earlier reclamation. Given a \texttt{session\_id}, a \emph{mutate}
signal identifies freed blocks invalidated by a context mutation, while an \emph{end} signal frees all blocks belonging to a completed session. Figure~\ref{fig:kv:reclaimdead} shows that dead blocks accumulate rapidly as retention grows. Either signal reduces this accumulation, but combining both reclaims blocks earlier and \textit{reduces accumulated storage by up to $36\times$ at
a one-day TTL}. Figure~\ref{fig:kv:reclaimcost} shows the corresponding cost benefit: early reclamation keeps infrastructure cost low even with very long retention by preventing dead blocks from accumulating. Thus, lifecycle signals enable longer retention by giving providers hints to keep useful prefixes longer while promptly reclaiming blocks that are no longer reusable.

\findingimpbox{
Longer retention improves prefix reuse, but dead blocks from mutations and completed sessions quickly increase storage overhead. Context reduction remains necessary to control the read and miss costs of long contexts.
}{
\textbf{Serving systems} and \textbf{agent harnesses} should be co-designed to selectively retain useful state and reclaim dead blocks early. Harnesses can expose lifecycle hints such as \emph{mutation} to reclaim invalidated blocks, \emph{pause} to offload state, \emph{resume} to prefetch it, and \emph{end} to release it. \textbf{Users} can reduce cost by compacting long sessions or starting a new session after long breaks to avoid expensive misses.
}

\section{Benchmark vs. Production Workloads}
\label{sec:bench}
Benchmark replay is commonly used to evaluate agent-serving systems, but it
differs substantially from human-driven traffic. We compare the two
in terms of duration, context growth, tool use, and cacheability, identifying
serving behaviors that benchmark replay might miss.

\noindent\textbf{Benchmarks run shorter and miss user idle time.}
Figures~\ref{fig:bench:turndur} and~\ref{fig:bench:sessdur} compare the execution structure of the two workloads. The median SWE-Bench turn lasts 188\,s compared with
61\,s for human-driven turns, as the benchmark agent receives one issue and works continuously
toward completion.
Across multiple user turns, however, the median session lasts
30 minutes overall compared with only 3.2 minutes for SWE-Bench. Benchmark
replay therefore misses the bursty pattern of LLM--tool execution separated by long user idle periods.
Once a SWE-Bench task finishes, there is no need to retain context as the session has ended.

\noindent\textbf{Benchmarks carry shorter contexts and understate production memory pressure.}  Figure~\ref{fig:bench:prompt} shows that SWE-Bench starts with relatively large user prompts, with a median of 1.4K tokens and little variation across tasks. Prompts in human-driven sessions are typically shorter but have a long tail, as users sometimes provide large inputs such as error logs or code. Human-driven sessions span multiple turns, causing the context to grow substantially over time. Figure~\ref{fig:bench:input} shows that the median request in these sessions contains 129K input tokens, compared with 25K for SWE-Bench, making benchmark requests substantially cheaper to retain in memory.

\begin{figure}[!tb]
    \centering
    \begin{subfigure}[b]{0.48\columnwidth}
        \includegraphics[width=\linewidth]{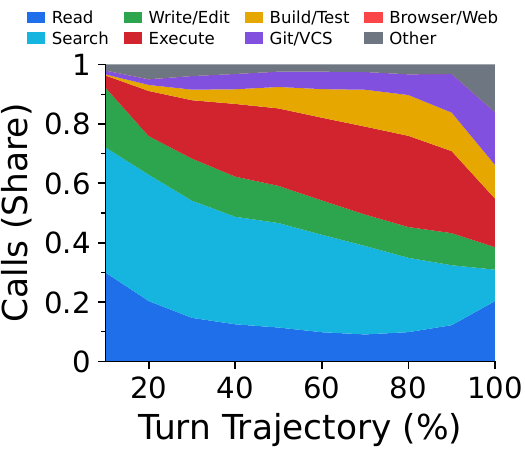}
        \caption{SWE-Bench}
        \label{fig:bench:trajectory-swebench}
    \end{subfigure}
    \hfill
    \begin{subfigure}[b]{0.48\columnwidth}
        \includegraphics[width=\linewidth]{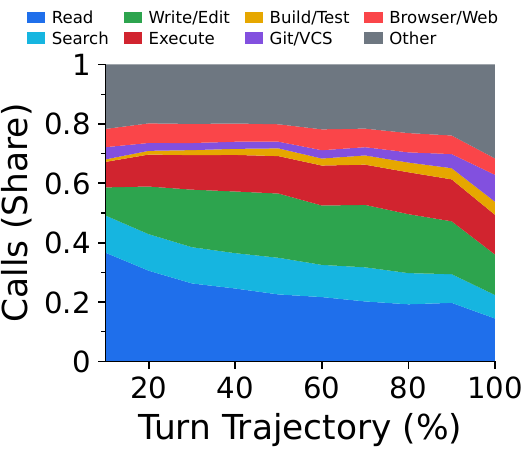}
        \caption{Human-driven}
        \label{fig:bench:trajectory-production}
    \end{subfigure}
    \vspace{-0.5 em}
    \caption{
    Tool usage evolves differently in benchmark and human-driven turn trajectories. (a) SWE-Bench shifts from Read/Search early to Execute and Build/Test later. (b) The tool mix remains more diverse throughout the turn.
    }
    \label{fig:bench:trajectory}
    \vspace{-2em}
\end{figure}

\noindent\textbf{Benchmarks need minutes of retention, while production reuse spans a day.} Figure~\ref{fig:bench:prefill} replays both workloads through the TTL simulator.
For SWE-Bench, a 1-minute TTL remains 26\% above the prefill floor, while 5 minutes captures nearly all reuse. In human-driven sessions, reuse persists across much
longer gaps. Even with a 15-minute TTL, prefill remains 61\% above the floor, and roughly one day is needed to
capture nearly all reuse. Caching is further complicated by context mutations, which can
invalidate previously reusable prefixes but are absent from SWE-Bench.
Benchmark-only evaluations therefore substantially understate the retention requirements observed in production.

\noindent\textbf{Tool trajectories are more phased in benchmark replay.}
To compare tool usage between the two workloads, we merge the categories of Table~\ref{tab:merged_share} into
eight coarser groups by purpose (\textsf{Read}, \textsf{Search}, \textsf{Write/Edit}, \textsf{Execute}, \textsf{Build/Test}, \textsf{Git/VCS}, \textsf{Browser/Web}, and \textsf{Other}),
since the SWE-Bench agent is restricted to performing its work through shell commands.
Figure~\ref{fig:bench:trajectory} shows that SWE-Bench follows a clear sequence
of work across a user turn. Early execution is dominated by repository exploration,
with most calls spent on \textsf{Read} and \textsf{Search}. Later,
\textsf{Execute}, \textsf{Build/Test}, and
\textsf{Git/VCS} become more common as the agent moves from understanding the codebase
to implementing and validating a solution. Human-driven trajectories are less structured: \textsf{Read} remains important throughout the turn, although its frequency decreases
over time. \textsf{Write/Edit}, \textsf{Execute}, and other operations become more common later
in the turn. These agents also use a broader mix of \textsf{Browser/Web} and
other tools. These changes are less distinct than in SWE-Bench, suggesting that evaluating tool use only through
benchmark replay can underrepresent the diversity of tool usage patterns in production.

\begin{figure}[!tb]
    \centering
    \begin{subfigure}[b]{0.48\columnwidth}
        \includegraphics[width=\linewidth]{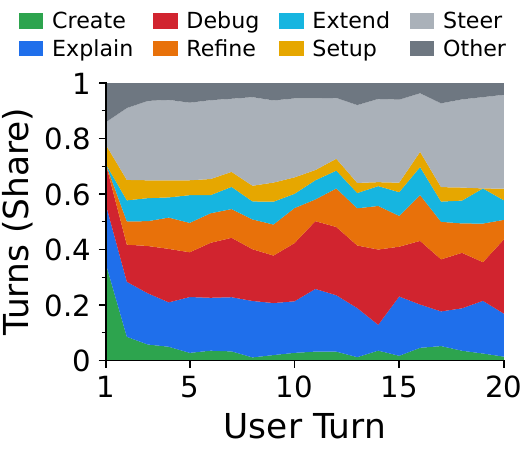}
        \caption{Intent mix by turn}
        \label{fig:sess:intent-turn}
    \end{subfigure}
    \hfill
    \begin{subfigure}[b]{0.48\columnwidth}
        \includegraphics[width=\linewidth]{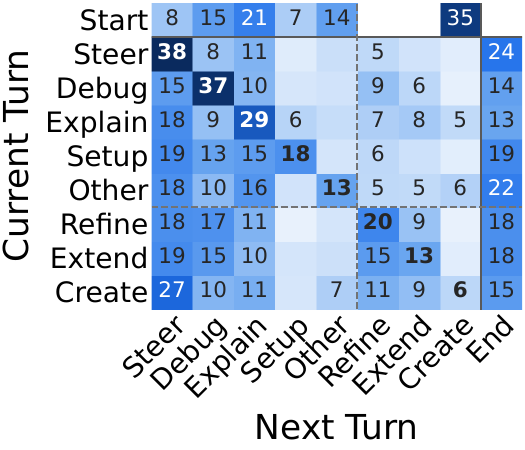}
        \caption{Turn-to-turn transitions}
        \label{fig:sess:intent-trans}
    \end{subfigure}
    \vspace{-0.5 em}
    \caption{
    User prompts shift from establishing tasks to guiding execution as sessions progress. (a) Opening turns are dominated by feature-creation requests, while later turns contain more steering requests. (b) User intent also exhibits phased transitions.
    }
    \label{fig:sess:intent}
    \vspace{-2em}
\end{figure}

\noindent\textbf{Users establish tasks early, then guide execution through persistent interaction phases.}
We use a large
language model to label roughly 10K turns from a random sample of 1.8K
sessions, providing several few-shot examples to the model. We classify turns into eight intents:
\textsf{Create} starts new work, \textsf{Extend} adds functionality or scope,
\textsf{Refine} modifies existing work, \textsf{Debug} addresses failures,
\textsf{Explain} asks for understanding, \textsf{Steer} provides nudges such as ``continue'' or ``yes,'' \textsf{Setup} configures the
environment, and \textsf{Other} captures remaining requests. Figure ~\ref{fig:sess:intent-turn} shows how user intent evolves over a session. Opening turns mainly establish what the agent should do, with \textsf{Create} accounting for 35\% of first turns. \textsf{Create} then drops sharply, while later turns increasingly guide work already in progress through \textsf{Steer}, \textsf{Refine}, and \textsf{Extend}. Together, these task-continuing intents account for 46\% of turns after the first. Figure ~\ref{fig:sess:intent-trans} shows that intents also follow common transition patterns. After a \textsf{Create} request, users often move into follow-up interaction, while \textsf{Steer}, \textsf{Debug}, and \textsf{Explain} often persist across consecutive turns. This locality may help harnesses detect task boundaries. When users shift to unrelated work, harnesses could suggest starting a new session or offloading the task to a subagent, avoiding unnecessary context growth.

\findingimpbox{
Evaluating serving systems only on benchmarks can understate the storage and retention requirements observed in production. Human-driven sessions last longer, carry larger contexts, contain idle gaps, and exhibit more diverse tool and user interaction patterns.
}{
\textbf{Serving systems} should evaluate on real workloads, or augment benchmarks with an orchestrator that answers clarification questions, writes short prompts to steer the session, and produces idle gaps.
}

\section{Related Work}
\label{sec:related}

\noindent\textbf{LLM and agentic serving systems.}
Prior work improves LLM serving through batching, memory management,
prefill--decode disaggregation, placement, and prefix caching. Orca, vLLM,
Sarathi-Serve, and vAttention~\cite{yu_orca_2022,kwon_efficient_2023,
agrawal_taming_2024,prabhu_vattention_2025} optimize request execution and
memory use, while Splitwise, DistServe, LoongServe, and
Llumnix~\cite{patel2024splitwise,zhong_distserve_2024,wu_loongserve_2024,
sun_llumnix_2024} place and migrate work across serving resources. Recent systems target agentic workloads more directly. Parrot, Agentix,
Autellix, and Ayo~\cite{lin_parrot_2024,luo2026agentix,
luo_autellix_2025,tan_ayo_2025} exploit agent structure for scheduling,
while InferCept, Conveyor, Continuum, and MORI~\cite{
abhyankar_infercept_2024,xu_conveyor_2024,li_continuum_2025,
xia_idleness_2026} manage KV cache across tool-call gaps. KVFlow, SAGA,
and Murakkab~\cite{pan2025kvflow,guo2026saga,chaudhry2026murakkab}
further use workflow structure for KV-cache management, scheduling, and
orchestration. A related body of work improves prefix reuse directly. SGLang and
Preble~\cite{zheng_sglang_2024,srivatsa_preble_2024} schedule around
shared prefixes, while Pensieve, MemServe, and LMCache~\cite{
yu_stateful_2025,hu_memserve_2024,liu_lmcache_2025,
vllm_prefix_caching_2026} retain or offload KV state across requests.
Prompt Cache, CachedAttention, and HCache~\cite{gim2024promptcache,
gao2024cachedattention,gao2025hcache} support reusable prompt state,
while CacheGen, Cake, and Strata~\cite{liu2024cachegen,jin2025cake,
xie2026strata} reduce KV movement cost. CacheBlend and
EPIC~\cite{yao2025cacheblend,hu2025epic} extend reuse beyond exact
prefixes, while HotPrefix, Marconi, Learned Prefix Caching, and
BatchLLM~\cite{li2025hotprefix,pan2025marconi,yang2025learnedprefix,
zheng2026batchllm} improve cache admission, eviction, or scheduling.
H2O, StreamingLLM, and SnapKV~\cite{zhang_h2o_2023,
xiao_streamingllm_2024,li_snapkv_2024} reduce KV-cache footprint through
eviction or compression, while Quest and InfiniGen~\cite{
tang_quest_2024,lee_infinigen_2024} selectively load needed state. As more serving systems target agentic workloads, representative evaluation becomes increasingly important. Our study characterizes production agent workloads and releases the underlying trace to support more realistic benchmarks and system evaluation.

\partitle{Workload analysis.}
Existing production LLM traces characterize request arrivals, token lengths, load variation, and prefix reuse across chat, API, and code-completion workloads but provide limited visibility into agent behavior ~\cite{xiang_servegen_2025,qin_mooncake_2025,patel2024splitwise,stojkovic_dynamollm_2024,qiu2025modserve,wang_kvcache_2025,nixon_year_2026}. Agent workloads are commonly studied through benchmarks including SWE-Bench and Terminal-Bench~\cite{jimenez_swebench_2024,merrill_terminalbench_2026}, GAIA and $\tau$-bench~\cite{mialon_gaia_2023,yao2025tau}, and AgentBench, WebArena, and OSWorld~\cite{liu_agentbench_2024,zhou_webarena_2024,xie_osworld_2024}. More recent work examines production coding-agent sessions. Agentic Coding in the Wild, TraceLab, CacheWise, and SWE-chat~\cite{liu_agentic_2026,zhu_tracelab_2026,tiwari_cachewise_2026,
baumann_swe-chat_2026} analyze client-side logs or shared sessions from Copilot, Claude Code, and Codex. However, these traces cover only a narrow set of agent harnesses and mostly expose timing information, limiting broader workload analysis. Our work provides a broader provider-side characterization and releases a richer trace with tool- and block-level information, supporting a wider range of downstream agentic workload analyses and characterization.

\section{Limitations and Future Work}
\label{sec:limitations}

Our trace provides a provider-side view of production coding-agent workloads, which introduces several limitations. Because we collected data at the inference service, we do not have access to precise client-side measurements of tool execution latency, and tool latency is also affected by users' devices. Most coding agents also do not expose explicit session identifiers, so we must reconstruct sessions. As a result, the sessions we reconstruct may differ from those defined by individual clients. \sysname{} does not constrain agent usage patterns and behavior, resulting in a heterogeneous workload whose characteristics may not fully generalize to services with more controlled or restricted workloads.

\section{Conclusion}
\label{sec:conclusion}

We present a provider-side characterization of production coding-agent workloads from \sysname{}. Our analysis shows that agentic workloads are structured around long-lived sessions, where growing context is repeatedly reused across bursts of LLM--tool execution but disrupted by user interaction and context mutation. These session dynamics directly affect serving decisions such as prefix retention, yet are not well represented in existing general LLM workload datasets and benchmarks. To support further research on realistic agentic workloads and serving systems, we release the trace and analysis pipeline at \url{https://github.com/HarvardMadSys/freeinference_agentic_trace}.

\bibliographystyle{plain}
\bibliography{paper}

\end{document}